\documentclass[11pt,a4paper]{article}

\usepackage[margin=28mm]{geometry}
\usepackage[T1]{fontenc}
\usepackage{lmodern}
\usepackage{iftex}
\ifPDFTeX
  \input{glyphtounicode}
\fi

\usepackage{amsmath,amssymb,amsthm,mathtools}
\usepackage{graphicx}
\usepackage{booktabs}
\usepackage[ruled,vlined,linesnumbered,noend]{algorithm2e}
\DontPrintSemicolon
\SetAlFnt{\small}
\SetAlCapFnt{\small\bfseries}
\SetAlCapNameFnt{\normalfont\small}
\SetAlgoSkip{medskip}
\SetKwInput{Input}{Input}
\SetKwInput{Output}{Output}
\SetKw{Return}{return}
\SetAlgoVlined
\usepackage[colorlinks=true,linkcolor=blue,citecolor=blue,urlcolor=black,pdflang=en-US,pdfdisplaydoctitle=true]{hyperref}

\theoremstyle{plain}
\newtheorem{theorem}{Theorem}[section]
\newtheorem{lemma}[theorem]{Lemma}
\newtheorem{proposition}[theorem]{Proposition}
\newtheorem{corollary}[theorem]{Corollary}

\theoremstyle{definition}

\theoremstyle{remark}
\newtheorem{remark}[theorem]{Remark}

\numberwithin{equation}{section}

\newcommand{\F}{\mathbb{F}_2}
\newcommand{\E}{\mathbb{E}}
\newcommand{\RP}{\mathrm{RP}}
\newcommand{\NP}{\mathrm{NP}}
\newcommand{\BQP}{\mathrm{BQP}}
\newcommand{\SZK}{\mathrm{SZK}}
\newcommand{\Bin}{\operatorname{Bin}}
\newcommand{\dist}{\operatorname{dist}}
\newcommand{\Ften}{\mathcal{F}_{10}}
\newcommand{\Pten}{\mathcal{P}_{10}}
\newcommand{\tailPhi}{\overline{\Phi}}
\newcommand{\Eb}{\E_{b}}
\newcommand{\Ea}{\E_{a}}
\newcommand{\Es}{\E_{\sigma}}

\newcommand{\papertitle}{Hamming Approximation for Strict 3-SAT with Vanishing Advantage}
\newcommand{\pdfauthors}{Aryeh Lev Zabokritskiy (Yohananov)}

\title{Hamming Approximation for Strict 3-SAT\\ with Vanishing Advantage}
\author{
  \normalsize Aryeh Lev Zabokritskiy (Yohananov)\\[0.5em]
  \small Department of Computer Science, MIGAL--Galilee Research Institute,\\
  \small Kiryat Shmona, Israel, and Department of Computer Science, Tel-Hai\\
  \small University of Kiryat Shmona in the Galilee, Kiryat Shmona, Israel\\[0.25em]
  \small\href{mailto:yuhanalev@telhai.ac.il}{\texttt{yuhanalev@telhai.ac.il}}\\[0.5em]
  \small ORCID: \href{https://orcid.org/0000-0003-3151-6192}{0000-0003-3151-6192}
}
\date{}

\hypersetup{
  pdftitle={\papertitle},
  pdfauthor={\pdfauthors}
}
\begin{document}

\maketitle

\begin{abstract}
For strict 3-SAT on an odd number $N$ of variables, we ask for one word
agreeing with some satisfying assignment in a majority of positions.
A uniform guess succeeds against a fixed solution with probability $1/2$.
For each fixed $0\le e<1/2$, raising the success probability to
$1/2+cN^{-e}$ for some $c>0$ in randomized polynomial time is equivalent
to $\RP=\NP$, even with a unique solution and exactly five occurrences
per variable. At $e=1/2$ we give an unconditional algorithm for all
satisfiable instances with at most five occurrences per variable.
When the radius differs from $N/2$ by $\Theta(N^a)$, $0<a\le1/2$,
the threshold exponent in this class becomes $1/2-a$, again measured
against a uniform guess for a fixed solution.
\end{abstract}



\section{Introduction}\label{sec:intro}

A search algorithm for satisfiability usually has to find a satisfying assignment.
How much easier is it to find a word that agrees with one in at least half the
positions? Two guesses suffice, since one of a word and its complement always
meets this target. We require a \emph{single} word. On an odd
number $N$ of variables a uniform guess succeeds with probability $1/2$ against
any fixed solution. We ask how small an improvement over random guessing can
still make this approximation as hard as finding a solution.

Following work on partial and approximate witnesses~\cite{FLN,GHLP,KS},
Sheldon and Young~\cite{SY} studied Hamming approximation for 3-CNF formulas,
in which each clause has at most three literals. At distance $N/2-N^\varepsilon$
for fixed $\varepsilon>0$, they showed that a deterministic polynomial-time
algorithm implies $\mathrm P=\NP$, and that randomized success with probability
$1/2+N^{-a}$ for fixed $a>0$ implies $\RP=\NP$. They asked what happens at
distance $N/2$. A formula is \emph{strict} if each clause contains three
distinct variables. Koch~\cite{Koch} settled the deterministic question even at
$N/2+c\sqrt{N\log N}$ for an absolute $c>0$. Ren~\cite{Ren} and
Mizohata~\cite{MizA} gave further proofs. Mizohata~\cite{MizB} treated every
fixed coefficient even with three positive and two negative occurrences
of each variable.
Campbell~\cite{CamA,CamB} gave formally verified proofs, including one for a
restricted class of strict formulas with odd $N$, three to seven occurrences
per variable and additional connectivity conditions. In a further paper, Mizohata~\cite{MizC}
gave an exact algorithm that runs in polynomial time when some solution has
bounded \emph{defect}, the number of clauses with exactly two true literals.

For randomized algorithms the relevant comparison depends on the radius $R=R(N)$.
A uniform word lies within Hamming distance $R$ of a fixed solution with probability
\[
 p_N=\Pr[\Bin(N,1/2)\le R(N)],\qquad q_N=1-p_N .
\]
With several solutions the success probability can be larger. At the
\emph{midpoint} $R=\lfloor N/2\rfloor$, the benchmark $p_N$ equals $1/2$ for odd
$N$ and is slightly larger for even $N$. Ren~\cite{Ren} and Mizohata~\cite{MizA}
showed that attaining failure probability at most $N^{-a}$, for fixed $a>0$,
up to radius $N/2+c_a\sqrt{N\log N}$ is equivalent to $\RP=\NP$.
At $N/2+c\sqrt N$, Mizohata~\cite{MizA} proved that any fixed positive gain
over $p_N$ on uniquely satisfiable formulas implies $\RP=\NP$.
Campbell~\cite{CamA} proved the fixed-gain result at the odd midpoint even
under uniqueness and the restrictions above. In these two fixed-gain proofs
the number of moments or blocks grows as the inverse square of the gain,
and the running time bounds cease to be polynomial as the gain tends to zero.

Campbell~\cite{CamA} asked about vanishing gains. Mizohata~\cite{MizA} attained
midpoint gains of order $N^{-3/2}$ for even $N$ and $N^{-5/2}$ for odd $N$ on
all satisfiable formulas, and asked whether a gain of $1/N$ under uniqueness
implies $\RP=\NP$. For algorithms restricted to the two constant words,
Mizohata~\cite{MizB} proved that attaining a gain of $N^{-a}$ over $1/2$ is
equivalent to $\RP=\NP$ at radii from the midpoint to $N-N^\alpha$, for fixed
$a>0$ and $0<\alpha<1$. At the odd midpoint Li~\cite{Li} derived $\NP\subseteq\SZK$
from success probability $1/2+c/\sqrt N$ with $c>\sqrt{\ln 2}$ on all uniquely
satisfiable strict formulas. Li~\cite{LiBias} also studied
distributions on solutions with small biases on single variables and pairs.
What gain suffices for $\RP=\NP$ if the answer is unrestricted and
each variable occurs only a bounded number of times?

Our first result answers Campbell's question about vanishing gains. Write
\[
 s_N=2R(N)-N+1,\qquad z_N=|s_N|/\sqrt{N-1},\qquad b_N=\min(p_N,q_N).
\]
Thus $s_N$ is zero at the odd midpoint and one at the even midpoint.
Throughout, $R(N)\in\{0,\ldots,N\}$ is computable in time polynomial in $N$.
We count the distinct variables occurring in the clauses, including auxiliary ones. A word succeeds if
it lies within distance $R(N)$ of some solution, and a gain is an
increase in success probability over $p_N$.

\begin{theorem}\label{thm:five}
Fix $0\le e<1/2$ and either parity of $N$.
\begin{enumerate}
\item[\textup{(i)}] Suppose $|s_N|=o(N^{1/2-e})$. On all sufficiently large
uniquely satisfiable strict 3-CNF formulas of this parity with exactly
three positive and two negative occurrences of every variable, a randomized
polynomial-time algorithm attaining gain $cN^{-e}$ for some $c>0$ exists
if and only if $\RP=\NP$. This holds even if the clause supports are
distinct and the incidence graph remains connected after deletion of
any one vertex, variable or clause.
\item[\textup{(ii)}] Suppose $b_N\ge N^{-\beta}$ for some fixed $\beta>0$.
On all sufficiently large satisfiable strict 3-CNF formulas with at most
five occurrences per variable, a randomized polynomial-time algorithm
attains gain at least
\[
 c\,b_N\min\{1,(1+|s_N|)/\sqrt N\}
\]
for some $c>0$. This bound also holds for distinct clause supports
with at most $\Delta$ occurrences per variable and at most $(2-\kappa)N$
clauses, for any fixed $\Delta$ and $\kappa>0$. At the odd midpoint
the supports in this extension may repeat.
\end{enumerate}
\end{theorem}

For example, at the odd midpoint even success $1/2+N^{-0.49}$
implies $\RP=\NP$, whereas $1/2+c/\sqrt N$ is attainable for some $c>0$.
More generally, when $1+|s_N|=\Theta(N^a)$ for $0\le a\le1/2$,
the dividing exponent for a gain $cN^{-e}$ is $1/2-a$. Below it the
equivalence in part (i) holds. At and above it part (ii) applies
unconditionally, since $b_N$ is then bounded below by a positive constant.

For larger radii the maximum possible gain $q_N$ can itself tend to zero.
Our second result measures the gain as a fraction of $q_N$.
Write $\Ften$ for the class of strict formulas with at most ten
occurrences per variable. A \emph{parity quartet} consists of four clauses on the
same three variables that forbid exactly the four assignments of one parity.
Let $\Pten$ consist of the formulas in $\Ften$ containing at least $N/2000$
pairwise disjoint parity quartets, where disjointness means sharing no variable. 

\begin{theorem}\label{thm:hard}
Suppose $q_N\ge N^{-\beta}$ for some fixed $\beta>0$ and all large $N$.
Fix $0\le e<1/2$ and either parity of $N$. On all sufficiently large
uniquely satisfiable formulas in $\Pten$ of this parity, a randomized
polynomial-time algorithm attaining gain $c q_N N^{-e}$ for some $c>0$
exists if and only if $\RP=\NP$.
\end{theorem}

Hardness holds on every larger class, including $\Ften$, and survives
the additional promise of defect at most $N^\xi$ for any fixed $\xi>0$
(Remark~\ref{rem:defect}). With a uniform polynomial-time quantum
algorithm the same guarantee implies $\NP\subseteq\BQP$
(Remark~\ref{rem:quantum}).

For the algorithm at exponent $1/2$ we measure the gain relative to
the smaller tail $b_N$. We require one distribution to work for each
solution separately.

\begin{theorem}\label{thm:sampler}
Fix $\beta,\varepsilon_0,\mu>0$ and an integer $\Delta\ge1$. Suppose
$b_N\ge N^{-\beta}$ and $|1-z_N^2|\ge\varepsilon_0$ for all large $N$.
In each case below a randomized polynomial-time algorithm attains
gain at least $c\,b_N(1+z_N)^3/\sqrt N$ for some $c>0$ against
\emph{each} solution of every sufficiently large satisfiable input.
\begin{enumerate}
\item[\textup{(a)}] $s_N\ne0$ and the formula is strict with at most
$\Delta$ occurrences per variable.
\item[\textup{(b)}] The 3-CNF formula contains at least $\mu N$
pairwise disjoint parity quartets.
\end{enumerate}
\end{theorem}

At and above the midpoint $b_N=q_N$. Thus away from $z_N=1$ the
exponent $1/2$ is again the threshold on $\Pten$, by case (b) with
$\mu=1/2000$, and also on $\Ften$ when $s_N\ge1$.
At the odd midpoint we obtain a gain of order $N^{-3/2}$ on all
satisfiable strict formulas of bounded occurrence (Proposition~\ref{prop:odd}).

We determine the optimal order of the simultaneous guarantee on
$\Pten$ even near $z_N=1$ (Theorem~\ref{thm:window}). For example, when
$s_N=\sqrt{N-1}$ the optimal simultaneous gain is of order $N^{-2}$.
Among formulas with defect zero at every solution, six occurrences
per variable suffice for this obstruction and five do not.
For the original objective, hitting the ball of \emph{some} solution,
we attain a gain of order $1/N$ there and $1/\sqrt N$ if there are
at least two solutions (Corollary~\ref{cor:some}).

We prove the result for ten occurrences first, since its proof must
control a small tail to high relative accuracy. Near the midpoint
a weaker estimate lets us reduce the occurrence bound to five.
Section~\ref{sec:setting} states the required exclusion property, and
Section~\ref{sec:reduction} derives Theorem~\ref{thm:hard} from it.
Section~\ref{sec:word} constructs the formulas. Sections~\ref{sec:moments}
and~\ref{sec:distribution} prove the moment and tail estimates
and deduce Theorem~\ref{thm:five}(i).
Section~\ref{sec:sampler} proves part (ii) and the other sampling bounds, and
Section~\ref{sec:conclusion} gives open questions.

\section{Setting and the Exclusion Property}\label{sec:setting}

We hash a prefix of the unique accepting input to a short label and
encode the label by a word. The word must fill almost all positions of
the formula. Every possible reply must be farther than $R(N)$ from
the words of nearly a $q_N$ fraction of the labels.

Throughout, $R(N)$ is a fixed radius function computable in time polynomial in $N$, with
$q_N\ge N^{-\beta}$ for a fixed $\beta>0$ and all large $N$. Constants denoted $C$ or $c$
may change from line to line and depend only on the fixed parameters; the only exception
is the constant $c$ of Theorem~\ref{thm:hard}, which keeps its meaning here and in
Section~\ref{sec:reduction}. In Sections~\ref{sec:setting}
to~\ref{sec:distribution} a bit $x$ is identified with the sign $(-1)^x$, and $\dist$
denotes Hamming distance. We write $\Phi$ for the standard normal distribution function,
$\tailPhi=1-\Phi$ and $\phi=\Phi'$. A formula is always given by a list of clauses; its
number $N$ of variables is at most its length, the total number of literal occurrences,
so a running time polynomial in $N$ is polynomial in the length; for formulas in
$\Ften$, whose length is at most $10N$, the converse also holds.

A circuit has gates of fan-in at most two over the basis of all such Boolean functions, including constants, and
one output gate; its size counts inputs and gates. An input on which the circuit
outputs~$1$ is \emph{accepting}. The proof of Theorem~\ref{thm:hard} passes through the
search problem for circuits with a unique accepting input, and connects it to Hamming
approximation by the following objects, which depend on a power of two $M$ and on a
string $\pi$ of public random bits of length polynomial in $M$:
\begin{itemize}
\item \emph{labels}, the elements of $\F^{\lambda}$, where $\lambda=\lambda(M)=O(\log M)$;
\item a \emph{word} $W_\pi(\theta)\in\{0,1\}^{A}$ for every label $\theta$, where
$A=A(M)$ satisfies $M\le A\le M^{2}$;
\item a \emph{formula} $\varphi_\pi(\mathcal V,i,H)$ for every circuit $\mathcal V$ of
size at most $M^{\gamma}$, with $\gamma$ as in Proposition~\ref{prop:label} and with any
number $r$ of inputs, every index $0\le i\le r$ and every matrix
$H\in\F^{\lambda\times i}$; exactly $A$ of its variables are designated as
\emph{displayed}.
\end{itemize}
The formula is built so that, when $\mathcal V$ has a unique accepting input $w$, its
unique satisfying assignment shows, on the displayed variables, the word of the label
$Hw_{\le i}$ obtained by hashing the prefix $w_{\le i}$ of length $i$ of $w$ with $H$. Words
and formulas are computable in time polynomial in $M$.

\begin{proposition}\label{prop:label}
Fix $0\le\eta<1/2$ and a parity $\varpi\in\{0,1\}$. There are constants $\tau>0$ and
$0<\gamma<(1/2-\eta)/8$, depending only on $\eta$, and labels, words and formulas as
above, depending also on $\beta$ and $\varpi$, such that for all sufficiently large $M$ the following hold.
\begin{enumerate}
\item[\textup{(i)}] For every $\pi$, the formula $\varphi_\pi(\mathcal V,i,H)$ belongs to
$\Pten$, and its number $N$ of variables satisfies $N\equiv\varpi\pmod2$ and
$A\le N\le A+A^{1/2-\eta-\tau}$.
\item[\textup{(ii)}] For every $\pi$, if $\mathcal V$ has exactly one accepting input
$w$, then $\varphi_\pi(\mathcal V,i,H)$ has exactly one satisfying assignment, and its
restriction to the displayed variables is $W_\pi(Hw_{\le i})$, where $w_{\le i}$ is the
prefix of $w$ of length $i$, as above.
\item[\textup{(iii)}] With probability $1-o(1)$ over $\pi$ as $M\to\infty$, the
following holds for every integer $N$ with $A\le N\le A+A^{1/2-\eta-\tau}$ and every
$y\in\{0,1\}^{A}$:
\begin{equation}\label{eq:exclusion}
  \#\bigl\{\theta\in\F^{\lambda}:\ \dist\bigl(W_\pi(\theta),y\bigr)>R(N)\bigr\}
  \ \ge\ 2^{\lambda}\,q_N\bigl(1-N^{-\eta}\bigr).
\end{equation}
\end{enumerate}
\end{proposition}

Parts (i) and (ii) hold for every choice of the public randomness. Part (iii) is the
single statistical statement; it involves neither the circuit nor the matrix $H$, and it
holds for most $\pi$. We call $\pi$ \emph{good} if the event in (iii) holds. For given
$N$, we say that $y\in\{0,1\}^A$ \emph{excludes} a label $\theta$ if
$\dist(W_\pi(\theta),y)>R(N)$; thus \eqref{eq:exclusion} says that every $y$ excludes at
least $2^{\lambda}q_N(1-N^{-\eta})$ labels.

The three parts are used as follows. If a word on all $N$ variables is within distance
$R(N)$ of the satisfying assignment, then its displayed part does not exclude the true
label $Hw_{\le i}$. On the other hand, by \eqref{eq:exclusion}, every answer excludes
almost a $q_N$ fraction of all labels. A uniformly random word excludes any given label
with probability close to $q_N$, so \eqref{eq:exclusion} says that no answer, however
chosen, excludes noticeably fewer labels than a uniformly random word does on average. If
$\eta>e$, where $e$ is the exponent in Theorem~\ref{thm:hard}, then the relative slack
$N^{-\eta}$ is smaller than the relative advantage $cN^{-e}$ of the algorithm for large
$N$; the reduction in Section~\ref{sec:reduction} exploits this gap. The bound
$N-A\le A^{1/2-\eta-\tau}$ in (i) serves the same purpose: the variables outside the word
are ignored in \eqref{eq:exclusion}, and they are too few to change the binomial tail by
a relative amount $N^{-\eta}$. These variables carry the circuit and the computation of
the label and of the word; their number is polynomial in the circuit size $M^{\gamma}$
and in $\log M$, and the bound on $\gamma$ keeps it below $A^{1/2-\eta-\tau}$. Their
number, and hence $N$, may change with $i$ and $H$, because the part of the formula that
computes $Hw_{\le i}$ does, while the reduction uses one $\pi$ throughout; this is why
(iii) is stated for all $N$ in an interval.

Section~\ref{sec:reduction} uses Proposition~\ref{prop:label} as a black box. The
construction and parts (i) and (ii) are in Section~\ref{sec:word}. Part (iii) is proved
in three steps: Section~\ref{sec:moments} establishes moment properties that hold for
most $\pi$, Section~\ref{sec:distribution} deduces from them that the word of a random
label consists of a bounded number of independent segments, each at a distance from any
fixed word that is nearly normally distributed, and the end of
Section~\ref{sec:distribution} converts this into \eqref{eq:exclusion}.

\section{From Exclusion to Search}\label{sec:reduction}

We prove Theorem~\ref{thm:hard} assuming Proposition~\ref{prop:label}.
We recover a circuit's unique accepting input one bit at a time, keeping
a short list of candidate prefixes. The main point is that we can delete
many candidates at once with little risk of losing the true prefix.
Fix $e$ and a parity $\varpi$. Choose $e<\eta<1/2$, and let
$\mathcal A$ attain the stated gain for some $c>0$. Let $\tau,\gamma,A,\lambda$ and
the formulas $\varphi_\pi$ and words $W_\pi$ be as in Proposition~\ref{prop:label} for
this $\eta$ and $\varpi$, and put $\Lambda=2^{\lambda}$, the number of labels, which is
polynomial in $M$.

\subsection{Unique search}

Algorithm~\ref{alg:search} uses Ren's prefix deletion~\cite{Ren}, the
exclusion frequencies of Ren and Campbell~\cite{Ren,CamA}, and
Mizohata's balanced linear hash~\cite{MizB}. Our contribution here is
the exclusion guarantee of Proposition~\ref{prop:label} and the control
of relative errors in Lemma~\ref{lem:deletion}.

For an input circuit $\mathcal V$, take the least power of two $M>M_0$
with $M^\gamma\ge|\mathcal V|$ and set
$u=\lceil 2\beta\rceil+3$. We fix $M_0$ at the end of this subsection.
It depends on the threshold for $\mathcal A$ and on $e,c,\beta,\varpi$,
independently of $\mathcal V$. Every query has $N\ge A\ge M>M_0$ variables.
We use one public string $\pi$ throughout and fresh randomness for each call.
\par\begin{algorithm}[H]
\caption{Recovering an accepting input by prefix deletion}\label{alg:search}
\Input{A circuit $\mathcal V$ with $r$ inputs and a unique accepting input $w$}
\Output{An $r$-bit word equal to $w$ with probability at least $1/2$}
Draw $\pi$ as in Proposition~\ref{prop:label} and set $\mathcal L_0\gets\{\text{empty prefix}\}$\;
\For{$i=0,\ldots,r-1$}{
  $\mathcal L\gets\{xb:x\in\mathcal L_i,\ b\in\{0,1\}\}$\;
  \While{$|\mathcal L|\ge4\Lambda^2$}{
    Find a balanced matrix $H$ for $\mathcal L$\;
    Form $\varphi\gets\varphi_\pi(\mathcal V,i+1,H)$ and let $N$ be its number of variables\;
    Run $\mathcal A$ on $\varphi$ independently $N^u$ times\;
    Choose a label $\theta^*$ excluded most often by the answers\;
    $\mathcal L\gets\{x\in\mathcal L:Hx\ne\theta^*\}$\;
  }
  $\mathcal L_{i+1}\gets\mathcal L$\;
}
\Return an accepting input in $\mathcal L_r$ if one exists, and $0^r$ otherwise\;
\end{algorithm}

\emph{Balancing.} For $m=|\mathcal L|$, a matrix $H\in\F^{\lambda\times(i+1)}$
is \emph{balanced} if every bucket
$\{x\in\mathcal L: Hx=\theta\}$, $\theta\in\F^\lambda$, has at least $m/(2\Lambda)$
elements. For a uniformly random $H$, two distinct elements collide with probability
exactly $1/\Lambda$, so the bucket sizes $n_\theta$ satisfy
\[
  \E\sum_{\theta}\Bigl(n_\theta-\frac m\Lambda\Bigr)^2
  =\E\sum_\theta n_\theta^2-\frac{m^2}{\Lambda}
  =m+\frac{m(m-1)}{\Lambda}-\frac{m^2}{\Lambda}<m .
\]
A bucket with fewer than $m/(2\Lambda)$ elements would alone contribute more than
$m^2/(4\Lambda^2)\ge m$ to the sum. Hence any $H$ for which the sum does not exceed its
expectation is balanced, and such an $H$ is found by the method of conditional
expectations, fixing the entries of $H$ one at a time: when some rows and an initial part
of one row are fixed, the conditional collision probability of each pair is zero, or a
power of $1/2$ that is read off from the fixed entries, and there are fewer than
$m^2\le 64\Lambda^4$ pairs.

\emph{Sampling.} For each $\theta$ let $f_\theta$ be the fraction of answers
that exclude $\theta$ in \eqref{eq:exclusion}. We compute it by comparing the
displayed bits of each answer with $W_\pi(\theta)$ at radius $R(N)$.

\emph{Deletion.} Each iteration of the inner loop deletes the bucket of
a maximizer $\theta^*$ of $f_\theta$, removing at least a $1/(2\Lambda)$
fraction of the current list. Ties may be broken arbitrarily.

Since $|\mathcal L_i|<4\Lambda^2$, the extended list has fewer than
$8\Lambda^2$ entries. At most $2\Lambda\ln 2+1$ deletions suffice to
halve its size if the loop has not already stopped. Thus the running
time is polynomial.

\begin{lemma}\label{lem:deletion}
Suppose that $\pi$ is good and $M$ is sufficiently large. In each deletion step, if the
current list contains $w_{\le i+1}$, then, conditionally on everything before the step,
with probability at least $1-\exp(-N)$ over the runs of $\mathcal A$ in this step, the
deleted bucket does not contain $w_{\le i+1}$.
\end{lemma}

\begin{proof}
Let $\theta^{\circ}=Hw_{\le i+1}$ be the true label. By
Proposition~\ref{prop:label}(i) and (ii), $\varphi$ is a uniquely satisfiable formula in
$\Pten$ with $N\equiv\varpi\pmod2$ variables, and its satisfying assignment shows
$W_\pi(\theta^{\circ})$ on the displayed variables. If an answer of $\mathcal A$ succeeds,
it is within distance $R(N)$ of the satisfying assignment on all variables, hence on the
displayed ones, so it does not exclude $\theta^{\circ}$. By the hypothesis on
$\mathcal A$, each run therefore excludes $\theta^\circ$ with probability at most
\[
   1-p_N-c\,q_NN^{-e}=q_N\bigl(1-cN^{-e}\bigr).
\]
On the other hand, $N$ lies in the range of Proposition~\ref{prop:label}(iii), so by
\eqref{eq:exclusion} every answer excludes at least $\Lambda q_N(1-N^{-\eta})$ labels.
Averaging over the runs, $\Lambda^{-1}\sum_\theta f_\theta\ge q_N(1-N^{-\eta})$ for every
outcome of the runs, and in particular $f_{\theta^{*}}\ge q_N(1-N^{-\eta})$. The runs are
independent, so by Hoeffding's inequality~\cite{Hoeffding} the probability that
$f_{\theta^\circ}\ge q_N(1-N^{-\eta})$ is at most
\[
  \exp\Bigl(-2N^{u}q_N^2\bigl(cN^{-e}-N^{-\eta}\bigr)^2\Bigr)
  \le\exp\Bigl(-\tfrac{c^2}{2}N^{u-2\beta-2e}\Bigr)\le\exp(-N)
\]
for large $N$, since $q_N\ge N^{-\beta}$, $\eta>e$ and $u-2\beta-2e>1$. Outside this
event $f_{\theta^\circ}<f_{\theta^{*}}$, so $\theta^{*}\ne\theta^\circ$.
\end{proof}

There are polynomially many deletion steps, so by
Lemma~\ref{lem:deletion} and Proposition~\ref{prop:label}(iii) the procedure outputs $w$
with probability $1-o(1)$ as $M\to\infty$, hence at least $1/2$ if $M_0$ is large. The procedure
never needs to recognize whether $\pi$ is good.
We stop each call to $\mathcal A$ at its polynomial time bound and replace a missing
or malformed reply by $0^N$. Thus the procedure also runs in polynomial time
when $\mathcal V$ does not have exactly one accepting input.

\subsection{Proof of Theorem~\ref{thm:hard}}

Let $\psi$ be a CNF formula on $n$ variables. Following Valiant and Vazirani~\cite{VV},
for each $j=1,\dots,n+1$ choose a uniformly random affine map
$g_j\colon\F^{n}\to\F^{j}$ and let $\mathcal V_j$ be a circuit that accepts $x$ if and
only if $\psi(x)$ holds and $g_j(x)=0$. If $\psi$ has $S\ge1$ satisfying assignments,
there is a $j$ with $S\,2^{-j}\in[1/4,1/2]$, and for this $j$ the events $g_j(x)=0$, for the
satisfying assignments $x$, are pairwise independent and each has probability $2^{-j}$, so exactly one satisfying assignment is
mapped to zero with probability at least $S\,2^{-j}-(S\,2^{-j})^2\ge3/16$. Run the
unique search procedure on every $\mathcal V_j$ and accept $\psi$ if one of the outputs
satisfies $\psi$. A satisfiable $\psi$ is accepted with probability at least
$3/32$ and an unsatisfiable one never. Hence satisfiability is in $\RP$ and
$\RP=\NP$.

Conversely, if $\RP=\NP$, test both values of each variable in turn and
retain a value for which the residual formula is declared satisfiable.
Amplify each test to error at most $4^{-N}$ using the original number $N$
of variables throughout. This takes time polynomial in the input length.
With fresh randomness, even conditional on the preceding answers each test
errs with probability at most $4^{-N}$. The union bound over at most $2N$
tests gives success probability at least $1-N\cdot2^{1-2N}$ on every
satisfiable input. This exceeds $1-q_N(1-cN^{-e})$ for large $N$ whenever
$e>0$ or $c<1$, since $q_N\ge N^{-\beta}$. \qed

\begin{remark}\label{rem:quantum}
The reduction uses $\mathcal A$ only as a source of independent answers. If
$\mathcal A$ is a uniform polynomial-time quantum algorithm whose answer is the classical string
obtained by a final measurement,
the same reduction is a polynomial-time quantum algorithm with one-sided error for
satisfiability, so $\NP\subseteq\BQP$. Conversely, if $\NP\subseteq\BQP$, the search
argument above, with a quantum decision procedure amplified to error $4^{-N}$, gives a
quantum algorithm that returns a satisfying assignment with probability at least
$1-N\cdot2^{1-2N}$.
\end{remark}

\section{A Word Family with Ten Occurrences per Variable}\label{sec:word}

This section defines the words $W_\pi(\theta)$ and the formulas $\varphi_\pi$ of
Proposition~\ref{prop:label} and proves parts (i) and (ii). The word is made of many
\emph{blocks}. A block expands a short array of initial bits through layers of parity
gates, and all gate outputs are displayed. We first fix the parameters, then describe the
gates, one block, the way initial bits are produced from a label, and finally the formula.

\subsection{Parameters}\label{ssec:parameters}

Given $0\le\eta<1/2$ and $\beta>0$, fix the following constants in this order. Their roles are
indicated in brackets and are recalled where they are used.
\begin{itemize}
\item $\eta'=(\eta+1/2)/2$ [the normalized distance from the word of a random simple label to any
fixed word will be normal up to an error $D^{-\eta'}$ in Kolmogorov distance, where $D$ is
the length of that word];
\item a rational $\gamma$ with $0<\gamma<(1/2-\eta)/8$ [there are about $M^{\gamma}$
blocks at each scale, and circuits of size at most $M^{\gamma}$ are admitted; rationality
makes $\lceil M^{\gamma}\rceil$ computable exactly], and
$\tau=(1/2-\eta-3\gamma)/2$ [the slack of Proposition~\ref{prop:label}]; only the
consequences $3\gamma<1/2-\eta$ and $(1+\gamma)\eta'<1/2$ of the bound on $\gamma$ are
used;
\item a multiple $\ell$ of $12$ with $\gamma\ell>12$ [the order of the expansion of the
characteristic function in Section~\ref{sec:distribution}, where $\ell/2$ must be
even and $\ell\ge3$], the moment order $k=4\ell$ [the degree in Lemma~\ref{lem:transfer}], and $\varkappa=4(k+5)$ [the smallest scale is about
$L^{\varkappa}$, which keeps the error term of Proposition~\ref{prop:moments} small at
every scale];
\item an integer $J>(1+\gamma)/\gamma$ [the number of tables combined for each shift
bit; the inequality is used at the end of the proof of
Proposition~\ref{prop:kolmogorov}];
\item an integer $\nu\ge2$ with $\sqrt{\eta'}-\sqrt{(\beta+1)/\nu}>\sqrt{\eta}$ [the
number of independent copies of the word; the inequality is used in the coupling at the
end of Section~\ref{sec:distribution}].
\end{itemize}
Let $M$ be a power of two, $L=\log_2M\ge4$ and $T=\lceil M^{\gamma}\rceil$. A
\emph{scale} is a power of two $n$ with $L^{\varkappa}\le n\le M$. There are $T$ blocks
at each scale; we write $I$ for the total number of blocks, so that $I\le TL$. Let $K$ be the least power of two with
$K\ge I^2$, and let $\rho=\lceil(2k+4)L\rceil$.

\subsection{Two gates}

A \emph{triple gate} has input variables $g_1,g_2,g_3$ and output variables
$g_{12},g_{13},g_{23},g_{123}$, seven distinct variables, and consists of the twelve
clauses that express the six implications
\begin{equation}\label{eq:gate}
\begin{aligned}
 g_1=0&\ \Rightarrow\ g_{123}=g_{23}, &\qquad g_1=1&\ \Rightarrow\ g_{13}\ne g_3,\\
 g_2=0&\ \Rightarrow\ g_{23}=g_3, &\qquad g_2=1&\ \Rightarrow\ g_{123}\ne g_{13},\\
 g_{12}=0&\ \Rightarrow\ g_{23}=g_{13}, &\qquad g_{12}=1&\ \Rightarrow\ g_{123}\ne g_3 .
\end{aligned}
\end{equation}
Each implication is expressed by two clauses on three distinct variables; for instance,
the first is
$(g_1\vee g_{123}\vee\neg g_{23})\wedge(g_1\vee\neg g_{123}\vee g_{23})$. A \emph{pair
gate} has inputs $g_1,g_2$ and output $g_{12}$ and consists of the parity quartet that
forbids the four assignments with $g_1\oplus g_2\oplus g_{12}=1$.

\begin{lemma}\label{lem:gate}
An assignment satisfies the clauses of a triple gate if and only if
\[
  g_{12}=g_1\oplus g_2,\quad g_{13}=g_1\oplus g_3,\quad g_{23}=g_2\oplus g_3,\quad
  g_{123}=g_1\oplus g_2\oplus g_3 .
\]
The variables $g_1,g_2,g_{12}$ occur in four clauses of the gate and
$g_3,g_{13},g_{23},g_{123}$ in six. In a pair gate, $g_{12}=g_1\oplus g_2$ and every
variable occurs in four clauses.
\end{lemma}

\begin{proof}
If the four identities hold, the six implications in \eqref{eq:gate} are verified
directly; for example, if $g_{12}=0$ then $g_1=g_2$, so $g_{23}=g_{13}$. Conversely let
\eqref{eq:gate} hold and distinguish cases according to the value of $(g_1,g_2)$. If $(g_1,g_2)=(0,0)$,
then $g_{123}=g_{23}=g_3$; the value $g_{12}=1$ would give $g_{123}\ne g_3$, so
$g_{12}=0$ and $g_{13}=g_{23}=g_3$. If $(g_1,g_2)=(0,1)$, then $g_{123}=g_{23}$ and
$g_{123}\ne g_{13}$; the value $g_{12}=0$ would give $g_{23}=g_{13}$, so $g_{12}=1$,
$g_{123}\ne g_3$, and thus $g_{123}=g_{23}=g_3\oplus1$ and $g_{13}=g_3$. If
$(g_1,g_2)=(1,0)$, then $g_{13}\ne g_3$ and $g_{23}=g_3$; the value $g_{12}=0$ would give
$g_{23}=g_{13}$, so $g_{12}=1$ and $g_{123}\ne g_3$. If $(g_1,g_2)=(1,1)$, then
$g_{13}\ne g_3$ and $g_{123}\ne g_{13}$, so $g_{123}=g_3$; the value $g_{12}=1$ would
give $g_{123}\ne g_3$, so $g_{12}=0$ and $g_{23}=g_{13}=g_3\oplus1$. In each case the
four identities hold. The occurrence counts are read off from \eqref{eq:gate}, and the
statement on pair gates is immediate.
\end{proof}

We call a gate output \emph{heavy} if it occurs in six clauses of its gate and
\emph{light} if it occurs in four. A heavy output can still serve as an input that occurs
four times, namely as $g_1$ or $g_2$ of a triple gate or as an input of a pair gate; a
light output can still serve as the input $g_3$ of a triple gate. In both cases the
variable ends with exactly ten occurrences.

\subsection{Layers and blocks}\label{ssec:blocks}

Every variable of a block carries a \emph{color}, a nonzero vector of $\F^3$. Colors
serve two purposes: they guarantee that the inputs of a gate are distinct variables whose
values are linearly independent linear forms in the initial bits, and they will allow three shift bits per block to flip the signs of a whole
block in a controlled way. A triple
gate requires input colors $(c_1,c_2,c_3)$ forming an ordered basis of $\F^3$, a pair gate
two distinct colors, and outputs receive the sum of the colors of the inputs they add;
all output colors are nonzero. A \emph{layer with parameter $m$}, where $m$ is a multiple of
$840$, consists of $m$ triple gates, divided equally among the $168$ ordered bases, and
$m/5$ pair gates, divided equally among the $42$ ordered pairs of distinct colors. Its
input slots for heavy variables are the inputs $g_1,g_2$ of the triple gates and both
inputs of the pair gates, $12m/5$ in all; its input slots for light variables are the
$m$ inputs $g_3$ of the triple gates; and it produces $3m$
heavy and $6m/5$ light outputs. By the symmetry of the general linear group of $\F^3$
acting on colors, in each of these four groups (heavy input slots, light input slots,
heavy outputs, light outputs) each of the seven colors occurs equally often. A
\emph{class} is a type, heavy or light, together with a color; there are fourteen
classes.

The block at scale $n$ has layers with parameters
\[
  m_0=840L^2,\qquad m_{t+1}=840\Bigl\lfloor\frac{6m_t}{5\cdot840}\Bigr\rfloor ,
\]
for $t=0,1,\dots,t_n$, where $t_n$ is the largest index with $m_{t_n}\le n$. Since $m_0\ge8400$, we have
$1.1\,m_t\le m_{t+1}\le1.2\,m_t$. The block has an \emph{initial array} whose positions
are in bijection with the input slots of layer~$0$, with the same types and colors. For
every layer and every class, the input slots of the layer in that class are filled, in a
prescribed order, by the first entries of a permutation of the variables of that class in
the preceding array; the preceding array of layer~$0$ is the initial array and that of
layer $t+1$ is the set of outputs of layer~$t$. The variable that fills an input slot is the
\emph{source} of the slot. There are enough variables: for each color, layer $t+1$ needs
$12m_{t+1}/35$ heavy and $m_{t+1}/7$ light inputs, while layer $t$ produces
$3m_t/7\ge12m_{t+1}/35$ heavy and $6m_t/35\ge m_{t+1}/7$ light outputs of that color. The
collection of these permutations is the \emph{wiring} of the scale. The
\emph{displayed} variables of the block are all gate outputs of all layers; their number
is
\[
  d_n=\frac{21}{5}\sum_{t\le t_n}m_t,\qquad 3.5\,n\le d_n\le46.2\,n,
\]
because $m_{t_n}>n/1.2$ and $\sum_{t\le t_n}m_t\le11\,m_{t_n}$.

\begin{lemma}\label{lem:block}
For every wiring the gate clauses of a block have the following properties.
\begin{enumerate}
\item[\textup{(a)}] Every displayed variable occurs in at most ten gate clauses and every
initial position in at most six; all gate clauses are strict.
\item[\textup{(b)}] Every assignment of the initial array extends uniquely to a satisfying
assignment of the gate clauses. In it, every displayed variable $u$ is the sum over $\F$
of the initial bits in a set $\operatorname{mon}(u)$ of initial positions, and the colors
of the positions in $\operatorname{mon}(u)$ sum to the color $c(u)\ne0$ of $u$. In
particular $\operatorname{mon}(u)\ne\varnothing$.
\item[\textup{(c)}] The pair gates of the last layer are $m_{t_n}/5\ge d_n/231$ pairwise
disjoint parity quartets.
\end{enumerate}
\end{lemma}

\begin{proof}
(a) A variable is produced by one gate and is the source of at most one slot, since each
permutation lists every variable once; the count follows from Lemma~\ref{lem:gate} and the rule for heavy
and light variables. The variables of a gate are distinct because its inputs have
distinct colors and its outputs are new. (b) Apply Lemma~\ref{lem:gate} layer by layer;
colors are propagated by the same linear forms as bits. (c) The pair gates of one layer
have distinct outputs and distinct sources, and $d_n\le(21/5)\cdot11\,m_{t_n}$.
\end{proof}

In sign notation, part (b) says that the sign of $u$ is the monomial
$\xi_u(\sigma)=\prod_{p\in\operatorname{mon}(u)}\sigma_p$ in the signs
$\sigma_p$ of the initial positions $p$.

\subsection{Labels, seeds and color shifts}\label{ssec:labels}

It remains to say how a label of $O(L)$ bits determines the initial bits of all blocks.

The public string $\pi$ encodes the following independent random objects, uniformly
distributed (for the wirings, up to the ties discussed at the end of this subsection):
a wiring for each scale, used by all blocks of that scale; a \emph{mask}
$h_p\in\F^{\rho}$ for every initial position $p$ of every block; and, for each coordinate
$\kappa\in\{1,2,3\}$ and each $j\le J$, a \emph{table} $\mathsf T_{\kappa,j}$ of $K$ rows
in $\F^{I}$. A \emph{simple label} is a tuple
$\vartheta=(a,(\iota_{\kappa,j})_{\kappa\le3,j\le J})$ of a \emph{seed} $a\in\F^{\rho}$
and row indices $\iota_{\kappa,j}\in\{1,\dots,K\}$; it has
$\lambda_1=\rho+3J\log_2K=O(L)$ bits. The simple label $\vartheta$ determines, for each block $i$, a
\emph{color shift} $b_i=(b_{i,1},b_{i,2},b_{i,3})\in\F^3$ by
\begin{equation}\label{eq:shift}
  (b_{i,\kappa})_{i\le I}=\bigoplus_{j\le J}\mathsf T_{\kappa,j}[\iota_{\kappa,j}],
  \qquad\kappa=1,2,3,
\end{equation}
and the bit of an initial position $p$ of color $c(p)$ in block $i$ is
\begin{equation}\label{eq:initial}
   h_p\cdot a\ \oplus\ c(p)\cdot b_i .
\end{equation}
By Lemma~\ref{lem:block}(b), the displayed variable $u$ of block $i$ then has the sign
\begin{equation}\label{eq:displayedsign}
   \xi_u(a)\,(-1)^{c(u)\cdot b_i},\qquad
   \xi_u(a)=\prod_{p\in\operatorname{mon}(u)}(-1)^{h_p\cdot a}.
\end{equation}
Here $\xi_u(a)$ stands for $\xi_u(\sigma)$ with $\sigma_p=(-1)^{h_p\cdot a}$.
Let $D=T\sum_nd_n$ be the number of displayed variables of all blocks, so that
$3.5\,M^{1+\gamma}\le D\le 100\,M^{1+\gamma}$, and let
$w_\pi(\vartheta)\in\{0,1\}^{D}$ be the word of displayed bits. A \emph{label} is a
$\nu$-tuple $\theta=(\vartheta_1,\dots,\vartheta_\nu)$ of simple labels, and
\[
  W_\pi(\theta)=\bigl(w_\pi(\vartheta_1),\dots,w_\pi(\vartheta_\nu)\bigr)\in\{0,1\}^{A},
  \qquad A=\nu D,\quad\lambda=\nu\lambda_1 .
\]
The word is computable from $\pi$ and $\theta$ in polynomial time. For most choices of the masks, averaging over the seed gives exactly the
same expectations for polynomials of degree at most $k$ in the $\xi_u$
as starting the gates with independent uniform signs (Lemma~\ref{lem:transfer}).
The outputs themselves satisfy parity constraints. With independent uniform
color shifts, the signed agreement of each block with a fixed word has
conditional mean zero given the seed. The tables use $O(L)$ label bits
to approximate the threshold probabilities needed for these shifts
(Lemma~\ref{lem:tables}).

The permutations are generated from the bits of $\pi$ by sorting random keys of
$\lceil10L\rceil$ bits, with ties broken by index; ties occur with probability $o(1)$,
and conditionally on there being no ties the permutations are independent and uniform.

\subsection{The formula}\label{ssec:formula}

Given $\mathcal V$, $i$ and $H$, let $\mathcal C$ be the circuit that, on the inputs
$w_1,\dots,w_r$ of $\mathcal V$, computes $\mathcal V(w)$, the label
$\theta=Hw_{\le i}$, and from $\theta$, for each of the $\nu$ simple labels, the color
shifts by \eqref{eq:shift} and all initial bits by \eqref{eq:initial}, each initial bit
as the output of a gate of its own (a copy gate is added where necessary). Computing the
label $Hw_{\le i}$ needs $O(\lambda(r+1))$ gates. Each of the $O(TL^3)$ initial bits of
one simple label needs at most $\rho+2$ gates once the seven products $c\cdot b$ of the
color shift $b$ of its block with the nonzero colors $c$ are available; these products
take a bounded number of gates per block. A shift bit is
a sum of $J$ table entries, each selected by a binary tree of multiplexers over $K$
constants, so all shift bits need $O(JIK)=O(T^3L^3)$ gates. Since
$|\mathcal V|\le M^{\gamma}$, the circuit $\mathcal C$ has $O(M^{3\gamma}L^{3})$ gates.

The formula $\varphi_\pi(\mathcal V,i,H)$ is obtained from $\mathcal C$ in four steps.
\begin{enumerate}
\item \emph{Gate clauses.} Introduce a variable for every input and every gate of
$\mathcal C$, the clauses of width at most three that express each gate, and a unit
clause asserting that the output of $\mathcal V$ is~$1$. Gates are assumed to have
distinct input wires, so no clause repeats a variable; a gate fed twice by the same
wire computes a function of one wire and is replaced accordingly.
\item \emph{Representatives.} A \emph{place} of a variable $x$ is an occurrence of $x$
in a clause of step~1; if $x$ is an initial bit, it has one further place, its
\emph{port}. Replace every variable $x$ with $t\ge2$ places by \emph{representatives}
$x^{(1)},\dots,x^{(t)}$, one per place, and add the cyclic implications
$x^{(1)}\Rightarrow x^{(2)}\Rightarrow\dots\Rightarrow x^{(t)}\Rightarrow x^{(1)}$, which
force the representatives to be equal. The representative at the port is identified with
the corresponding initial position of its block.
\item \emph{Blocks.} Add the gate clauses of all blocks of all $\nu$ copies, with the
wirings of $\pi$.
\item \emph{Padding.} Bring every clause of width one or two, including the cyclic
implications, to width three by adding distinct fresh variables, called \emph{padding variables}, as
positive literals. Each padding variable comes with two further fresh variables, forming
a \emph{padding triple}, and with the seven clauses on this triple that exclude all its
nonzero assignments. Finally, if the number of variables occurring in the clauses
does not have parity $\varpi$, add one more such triple.
\end{enumerate}
The displayed variables of $\varphi$ are those of the blocks, in the order of
$W_\pi$.

\begin{proof}[Proof of Proposition~\ref{prop:label}\textup{(i)} and \textup{(ii)}]
All clauses are strict by construction. A displayed variable occurs in at most ten
clauses by Lemma~\ref{lem:block}(a). A representative at a port occurs in at most six gate
clauses and two cyclic implications; any other representative, or a variable occurring in
one place, in at most three clauses; a padding variable in seven clauses of its triple
and one padded clause; and the other variables of a padding triple in seven. Hence
$\varphi\in\Ften$. The number of variables outside the blocks is linear in the number of
gates of $\mathcal C$ and of initial positions, hence
$N-A=O(M^{3\gamma}L^{3})$, while $A\ge M^{1+\gamma}$. Since
$(1+\gamma)(1/2-\eta-\tau)>3\gamma+\tau$, this gives $N-A\le A^{1/2-\eta-\tau}$ for
large $M$; also $A\le M^2$ and $N$ has parity $\varpi$. By Lemma~\ref{lem:block}(c) the
blocks contain at least $A/231\ge N/2000$ pairwise disjoint parity quartets. This~proves~(i).

For (ii), consider a satisfying assignment. All variables of padding triples are zero, so the padded
clauses are equivalent to the original ones. The cyclic implications make all
representatives of a variable equal, so the clauses of step~1 hold for the common
values; these are therefore the values of the wires of $\mathcal C$ on an input accepted
by $\mathcal V$, that is, on $w$. In particular the initial positions carry the bits
\eqref{eq:initial} for the label $Hw_{\le i}$, and by Lemma~\ref{lem:block}(b) the
displayed variables are determined and show $W_\pi(Hw_{\le i})$. Conversely, the wire
values of $\mathcal C$ on $w$, the block values they determine, and zero on all padding
triples form a satisfying assignment of $\varphi$; hence it is the only one. No property
of $\pi$ was used.
\end{proof}

\begin{remark}\label{rem:defect}
The hardness implication of Theorem~\ref{thm:hard} still holds if the unique
solution is promised to have at most $N^\xi$ clauses with exactly two true literals,
for any fixed $\xi>0$. Indeed, take $\max(e,1/2-\xi)<\eta<1/2$ in
Section~\ref{sec:reduction}. In every block clause the number of true literals
is odd. For a pair gate this follows from its quartet. In each implication
of \eqref{eq:gate}, the control bit is the sum modulo two of the two compared
bits, and each of the two clauses negates an odd number of bits. All remaining
clauses use only the $N-A$ nondisplayed variables, so their number is at most
$10(N-A)/3\le(10/3)A^{1/2-\eta-\tau}\le N^\xi$ for large $N$.
\end{remark}

\subsection{Why ten occurrences are needed for these gates}\label{ssec:nine}

Rewriting the twelve clauses of a triple gate cannot bring the bound
down to nine while retaining the expansion of a block.

\begin{proposition}\label{prop:nine}
Start with $b$ variables and apply pair and triple gates to distinct
available inputs, with fresh outputs. Represent each gate exactly by
any strict 3-CNF on its own variables. If no variable occurs more than
nine times, the network has at most $2b$ gates.
\end{proposition}

\begin{proof}
Discard duplicate clauses. A pair gate needs all four clauses of its quartet. For a triple gate
index the seven variables by the nonzero vectors of $\F^3$, according
to their linear forms in Lemma~\ref{lem:gate}. Each clause forbids
an odd pattern on a line $\{u,v,u+v\}$, since an independent triple
takes all eight values. These are the seven lines of the Fano plane.
Each point lies on three lines and any two lines meet in one point.

Write $d_u$ for the occurrence count at $u$. Flip bit $u$ in each
of the eight solutions. Each clause at $u$ rejects two of these eight
nonsolutions, so $d_u\ge4$. For each value of the flipped bit at
least two clauses must forbid that value. If exactly two do, they
must use the same line. On distinct lines the two rejection sets
overlap, since given bit $u$ one further bit from each line can be
chosen independently.

Call points of count at most five light. Suppose six or more are light.
If some line has at least three clauses, choose two light points
$x,y$ on it and denote the third by $h$. At $x$ at most two clauses
lie off this line and they must forbid the same bit if there are two.
Indeed, if they split, the bit forbidden exactly twice at $x$ would
be forbidden on distinct lines. The same holds at $y$. Fix both bits
to avoid these off-line clauses and set the bit at $h$ to their sum.
Impose parity on the two other lines through $h$. These lines pair the
four remaining points, leaving four words. Every clause holds, since
every other line passes through $x$, $y$ or $h$. Yet just two of the
words are solutions, by independence of $x,y$.

Thus every line has at most two clauses. At each light point some bit
is forbidden exactly twice, so the point needs a line with two clauses
forbidding that bit. A line can serve
only one point, since distinct odd triples agree in just one position.
At least six of the seven lines must therefore have two clauses.
At least four points then lie on three such lines, contradicting the
assumption that six are light.

Thus every triple gate has two variables of count at least six,
each confined to that gate. Indeed every clause uses an output since
all input patterns extend, so no clause is shared with an earlier gate.
Each variable can belong to at most two gates. With $p$
pair gates and $t$ triple gates the count of gate-variable incidences
gives $3p+7t\le2(b+p+4t)-2t$, as claimed.
\end{proof}

\section{Moment Estimates}\label{sec:moments}

This section contains the three probabilistic properties of the public string $\pi$ on
which the analysis rests: the wirings give every block moments close to those of independent signs
(Proposition~\ref{prop:moments}), the masks transfer expectations of low-degree
polynomials from independent initial signs to the seed (Lemma~\ref{lem:transfer}), and the tables imitate independent color
shifts in all threshold tests (Lemma~\ref{lem:tables}). The parameters are those of
Section~\ref{ssec:parameters}, and $M$ is large.

\subsection{Blocks with independent initial signs}

For the wiring estimates through Proposition~\ref{prop:moments} we condition on
no sorting ties, so the permutations are independent and uniform. There are
$O(M)$ keys over all scales, since the wiring at a scale is shared and
$\sum_n d_n=O(M)$. Thus ties cost $O(M^2 2^{-10L})=O(M^{-8})$ in the
failure probability.

Fix a scale $n$ and let the initial signs $\sigma=(\sigma_p)$ of one block be independent
and uniform. Ordinarily a reply gives one sign per position. In the reduction
to five occurrences, several copies of the same bit give a sum of signs.
We therefore allow a \emph{center} $y$ to have integer coordinates
$1\le |y_u|\le B$, for an arbitrary fixed integer $B\ge1$.
Constants in the estimates may depend on $B$. Put
\[
  V(y)=\sum_u y_u^2,\qquad X_n(y)=V(y)^{-1/2}\sum_u y_u\,\xi_u(\sigma).
\]
Write $X_n^0$ for the same normalized sum with independent uniform signs
in place of the $\xi_u$. We write $\Es$ for the expectation over $\sigma$.

\begin{proposition}\label{prop:moments}
With probability $1-O(1/L)$ over the wirings, the following holds for every scale $n$
and every center $y$:
\begin{equation}\label{eq:moments}
  \Es X_n=0,\qquad
  \bigl|\Es X_n^{\,j}-\E(X_n^{0})^{j}\bigr|\le\epsilon_n:=Cn^{-1/2}L^{k+2}
  \quad(2\le j\le k).
\end{equation}
In particular $\Es X_n^{\,j}\le C$ for even $j\le k$, since $n\ge L^{\varkappa}$.
\end{proposition}

The proof has three steps: a reduction to the center with all signs $+1$, valid for every
wiring (inequality \eqref{eq:domination} below); a bound on the sums of signs within each class of each
layer (Lemma~\ref{lem:classsums}), obtained from a concentration inequality for
permutations (Lemma~\ref{lem:permutation}); and a count of the excess terms by the last layer containing an output of odd multiplicity (Lemma~\ref{lem:Dj}).

The first identity in \eqref{eq:moments} holds for every wiring, because every $\xi_u$ is a nonconstant
monomial by Lemma~\ref{lem:block}(b). For the second, fix the wiring and expand the
$j$th moment into ordered $j$-tuples of displayed variables. Tuples with every multiplicity even give the same contribution in both
models. For all other tuples the independent expectation vanishes and the
monomial expectation is zero or one. Their coefficients before normalization
have absolute value at most $B^j$. Thus for the unweighted sums $\Xi$ of
displayed signs and $\Xi^0$ of $d_n$ independent signs,
\begin{equation}\label{eq:domination}
  V(y)^{j/2}\,\bigl|\Es X_n(y)^j-\E(X_n^0)^j\bigr|
  \ \le\ B^j\bigl(\Es\Xi^j-\E(\Xi^0)^j\bigr),
\end{equation}
and the right-hand side is nonnegative. It therefore suffices to bound the right-hand
side on average over the wiring. Until the end of the proof of
Proposition~\ref{prop:moments}, expectations are over $\sigma$ and the wiring. For a layer
with parameter $m$, let $\Xi$ be the sum of the signs displayed up to
and including this layer, and let $U_g$ be the sum of the signs of the outputs of the
layer in class $g$. For the initial array, $\Xi=0$ and $U_g$ is the sum of the initial
signs in class $g$; we assign the initial array the parameter $m_0$. Write
$\|X\|_q=(\E|X|^q)^{1/q}$.

\begin{lemma}\label{lem:permutation}
Let $f$ be a function of independent uniform permutations that depends on at most $n_0$
entries in total and changes by at most $c_0$ when two values of one permutation are
exchanged. Then $\Pr[|f-\E f|\ge t]\le2\exp(-t^2/(2c_0^2n_0))$ for
every $t>0$.
\end{lemma}

\begin{proof}
Expose the relevant entries one at a time and consider the martingale of conditional
expectations of $f$. Two possible values of the next entry are related by the exchange of
these two values, which is a measure-preserving bijection between the corresponding
completions; hence the martingale differences are at most $c_0$, and the claim is the
Azuma--Hoeffding inequality~\cite{McDiarmid}.
\end{proof}

\begin{lemma}\label{lem:classsums}
For every layer, and for the initial array, with parameter $m$, and for every class $g$,
\begin{equation}\label{eq:classsums}
  \|U_g\|_{3k}+\|\Xi\|_{3k}\le C\sqrt{mL}.
\end{equation}
\end{lemma}

\begin{proof}
Let $B_0$ be a large constant. We show that, with probability at least $1-M^{-4k-4}$, every
class sum of every array is at most $B_0\sqrt{mL}$ in absolute value, where $m$ is the
parameter of the array. For the initial array this is Hoeffding's inequality. Consider a
layer with parameter $m$ and condition on everything before it, assuming the bound for the
preceding array, whose parameter $m'$ satisfies $m/1.2\le m'\le m$. The inputs of one
gate lie in distinct classes, so they are entries of different permutations: over the
wiring, each source is a uniformly random element of its class, and the sources of the
inputs of one gate are independent. Since the conditional expectation of a class sum is the sum of the conditional
expectations of its output signs, only this joint law of the inputs of a single gate is
used. Hence the conditional expectation of an output sign is a
product of two or three class means $U_g/s_g$ of the preceding array, where the class
sizes $s_g$ are at least $cm$. Each class mean is at most $B_0\sqrt{L/(c^2m')}$ and at
most~$1$ in absolute value, so the conditional expectation of a new class sum, a sum of at most $3m$
output signs, is at most $CB_0^2L$ in absolute value. This is at most $B_0\sqrt{mL}/2$
because $m\ge840L^2$ and $M$ is large. Exchanging two values of a permutation changes the
sources of two slots, hence at most eight output signs, and a new class sum by at most
$16$; the layer has fewer than $4m$ slots. By Lemma~\ref{lem:permutation}, a new class
sum deviates from its conditional expectation by more than $B_0\sqrt{mL}/2$ with
probability at most $2\exp(-cB_0^2L)$. For $B_0$ large, a union bound over the classes and the
at most $CL$ layers gives the claim.

On this event $|U_g|\le B_0\sqrt{mL}$, and $|\Xi|$ is at most the sum of the absolute values of
all class sums of all layers so far, which is $O(B_0\sqrt{mL})$ because the parameters grow geometrically.
On the complement all sums are at most $47M$ in absolute value. Since
$(47M)^{3k}M^{-4k-4}\le1$, the bound \eqref{eq:classsums} follows.
\end{proof}

The unweighted difference in parentheses in \eqref{eq:domination} counts the tuples whose product
has expectation one although some displayed variable occurs an odd number of
times. Grouping them by the last layer with such a variable leaves only pairs
to count in later layers.

\begin{lemma}\label{lem:Dj}
At scale $n$, for $2\le j\le k$, the sum $\Xi$ over the entire block satisfies
\[
  0\le \E\Xi^j-\E(\Xi^0)^j\le C n^{(j-1)/2}L^j .
\]
\end{lemma}

\begin{proof}
Fix the last layer containing an output of odd multiplicity, of parameter $m$. Suppose that
$r,t,u$ positions of the ordered tuple come from earlier layers, this layer
and later layers, respectively. The later signs cancel in pairs, with at most
$Cn^{u/2}$ choices. If $r+t=1$, the remaining sign has mean zero. Otherwise
sum the earlier factors to $\Xi_{\rm old}^r$, taking $\Xi_{\rm old}=0$ before
layer~$0$ and the empty product to be one.

In the chosen layer let $a\ge1$ distinct outputs occur oddly, on $p$ gates.
There are at most $Cm^{(t-a)/2+p}$ choices, since at most $(t-a)/2$ further
outputs occur and each gate has bounded size. On gate $i$ let $a_i$ be the
number of odd outputs and $b_i$ the number of input slots left after canceling
pairs in their product. Then $a_i+b_i\ge3$. Each output uses at least two
inputs, and two distinct outputs are distinct monomials. Write $b=\sum_i b_i$
and let $b'_g$ of these slots come from class $g$ of the preceding array.

The sources in each class are drawn without replacement. For fixed earlier
wiring and fixed sources, the expectation over $\sigma$ of $\Xi_{\rm old}^r$
times their product is nonnegative, since it is a sum of expectations of
monomials. Only after taking this expectation may we bound the sum by sampling
with replacement. Indeed, in a class of size $s_g\ge cm$ each ordered tuple
of $b'_g$ distinct sources has probability at most $Cs_g^{-b'_g}$, since
$b'_g\le3k$. With replacement the class mean is $U_g/s_g$. By H\"older's
inequality and Lemma~\ref{lem:classsums}, the resulting bound per choice of
current outputs is
\[
 C\,\E\Bigl[|\Xi_{\rm old}|^r\prod_g(|U_g|/s_g)^{b'_g}\Bigr]
 \le C(mL)^{r/2}(L/m)^{b/2},
\]
where $r+b\le3k$. Including the tuple counts, each pattern contributes at most
\[
 Cn^{u/2}m^{(r+t)/2}L^{r/2}
 \prod_{i=1}^p\bigl[m^{1-a_i/2}(L/m)^{b_i/2}\bigr].
\]
For $a_i=1,2$ or $a_i\ge3$ the factor is at most $L/\sqrt m$,
$\sqrt{L/m}$ or $1/\sqrt m$, respectively. Since $m\ge840L^2$ and $p\ge1$,
the product is at most $L/\sqrt m$. Now $r+t\ge2$, so geometric growth gives
$\sum_m m^{(r+t-1)/2}\le C n^{(r+t-1)/2}$. There are boundedly many
patterns, $u+r+t=j$ and $r/2+1\le j$, proving the bound.
\end{proof}

\begin{proof}[Proof of Proposition~\ref{prop:moments}]
For a fixed wiring let $\mathcal D_j^{\mathrm{w}}(n)\ge0$ be the right-hand side of
\eqref{eq:domination} for the whole block at scale $n$. By Lemma~\ref{lem:Dj} its
expectation over the wiring is at most $Cn^{(j-1)/2}L^{j}$. By Markov's inequality,
$\mathcal D_j^{\mathrm{w}}(n)\le Cn^{(j-1)/2}L^{j+2}$ except with probability $L^{-2}$,
and there are at most $kL$ pairs $(j,n)$. On the complement of these events,
\eqref{eq:domination} and $V(y)\ge d_n\ge3.5\,n$ give \eqref{eq:moments} for all centers at once.
No union bound over centers is involved.
\end{proof}

\subsection{From independent initial signs to the seed}

From now on the wirings of all scales are fixed. The $I$ blocks have disjoint sets of initial positions, and
in the \emph{reference model} all initial signs $\sigma_p$ of all blocks are independent
and uniform. In the \emph{seed model} $\sigma_p=(-1)^{h_p\cdot a}$ for a uniform seed
$a\in\F^{\rho}$.

\begin{lemma}\label{lem:transfer}
With probability $1-o(1)$ over the masks, every polynomial of degree at most $k$ in the
signs $\xi_u$ of the displayed variables of all blocks has the same expectation in the
seed model as in the reference model.
\end{lemma}

\begin{proof}
It suffices to consider a product of at most $k$ signs $\xi_u$. It is a monomial in the
initial signs. If every initial position has an even exponent, the product is $1$ in both
models. Otherwise its expectation is $0$ in the reference model, and in the seed model it
is $0$ unless the masks of the positions with odd exponent sum to zero, which has
probability $2^{-\rho}$. There are at most $2D^{k}$ products, and
$2D^{k}2^{-\rho}\le2(100M^{1+\gamma})^{k}M^{-2k-4}=o(1)$.
\end{proof}

We call the masks \emph{regular} if the conclusion of Lemma~\ref{lem:transfer} holds. A color
shift multiplies each $\xi_u$ by a constant sign, by \eqref{eq:displayedsign}. Hence, for
regular masks, the transfer applies to every polynomial of degree at most $k$ in the
displayed signs for fixed color shifts, and also to products of several such polynomials
with different color shifts and the same seed, as long as the total degree is at most
$k$.

\subsection{Tables}

The analysis of Section~\ref{sec:distribution} is carried out for independent uniform
color shifts. The following lemma allows us to replace them, at the very end (the last paragraph of the proof of
Proposition~\ref{prop:kolmogorov}), by the shifts \eqref{eq:shift} read from the tables. It is needed only for events defined by a
threshold on the sum of the displayed signs weighted by a center, one coordinate of the shifts at a time.

Fix a seed, a center for the word of one simple label, a coordinate $\kappa$, and the values of the
other two coordinates of all color shifts. By \eqref{eq:displayedsign}, the sum
$\sum_uy_us_u$ of the displayed signs $s_u$ weighted by the center $y$ is then
$\alpha_0+\sum_{i\le I}\alpha_i(-1)^{b_{i,\kappa}}$ with integers $\alpha_0,\alpha_i$
satisfying $|\alpha_0|\le BD$ and $\sum_i|\alpha_i|\le BD$. A \emph{threshold test} is the
indicator of an event $\sum_i\alpha_ix_i\ge\Theta_0$ on
$x\in\{\pm1\}^{I}$, with integers $|\alpha_i|\le BD$ and $|\Theta_0|\le BD+1$;
there are at most $(2BD+1)^{I}(2BD+3)$ threshold tests. Every event that the sum of the
displayed signs weighted by the center is at least, or exceeds, a real number is of this
form, after rounding the threshold to an integer and capping it at $\pm(BD+1)$.

\begin{lemma}\label{lem:tables}
With probability $1-o(1)$ over the tables, for every coordinate $\kappa$ and every
threshold test, the expectation of the test under the vector
$(b_{i,\kappa})_{i\le I}$ of \eqref{eq:shift} with uniform indices differs from its
expectation under a uniform vector in $\F^{I}$ by at most
\[
   \epsilon_{\mathrm{tab}}=\bigl(\mathrm e^{2}u_0/K\bigr)^{J/2}
   \le M^{-\gamma J/2+o(1)},\qquad u_0=\lceil IL^2\rceil .
\]
\end{lemma}

\begin{proof}
Fix $\kappa$ and a test, let $f$ be the test minus its mean under the uniform vector, and
let $Z$ be the average of $f$ over all $K^{J}$ index tuples. Expand $\E Z^{2u_0}$, the
expectation being over the tables, as an average over $2u_0$ index tuples. If some row of
some table is used by exactly one of the tuples, then, conditionally on all other rows,
the vector of that tuple is uniform and independent of the vectors of the other tuples,
so the term vanishes. In the remaining terms every table contributes at most $u_0$
distinct rows. Since $|f|\le1$ and $u_0\le K$,
\[
  \E Z^{2u_0}\le\Bigl(\binom K{u_0}u_0^{2u_0}K^{-2u_0}\Bigr)^{J}
  \le\bigl(\mathrm eu_0/K\bigr)^{u_0J}.
\]
By Markov's inequality, $|Z|>\epsilon_{\mathrm{tab}}$ with probability at most
$\mathrm e^{-u_0J}$. The number of tests is $\exp(O(IL))$ and $u_0\ge IL^2$, so by a union
bound over the tests and the three coordinates the conclusion fails with probability
$o(1)$. Finally
$u_0/K\le2L^2/I$ and $I\ge T\ge M^{\gamma}$.
\end{proof}

We call the tables \emph{regular} if the conclusion of Lemma~\ref{lem:tables} holds, and we
call $\pi$ \emph{regular} if the conclusion of Proposition~\ref{prop:moments} holds for its
wirings, no ties occur among the sorting keys, and its masks and tables are regular. By the three statements of this section and the remark on ties at the end of
Section~\ref{ssec:labels},
$\pi$ is regular with probability $1-o(1)$. Section~\ref{sec:distribution} shows that
every regular $\pi$ is good in the sense of Section~\ref{sec:setting}.

\section{From Moments to Relative Tails}\label{sec:distribution}

Fix a regular $\pi$ in the sense of Section~\ref{sec:moments}; all statements hold for
$M$ large. We first show that the score of a uniformly random simple label with respect to any
bounded integer center as above is close to
standard normal in Kolmogorov distance (Proposition~\ref{prop:kolmogorov}), and then
derive the exclusion bound
\eqref{eq:exclusion}.

\subsection{The score}

Fix a center $y$ for one simple label. Block $i$ lies at scale $n_i$,
has $d_i=d_{n_i}$ displayed positions and carries squared weight
$V_i=\sum_{u\text{ in block }i}y_u^2$. Write $V=\sum_i V_i$,
$w_i=V_i/V$ and $\epsilon_i=\epsilon_{n_i}$. Since $d_i\le V_i\le B^2d_i$,
we have $D\le V\le B^2D$, $\sum_iw_i=1$ and $\max_iw_i\le C/T$.
With the signs \eqref{eq:displayedsign} put
\[
  X_i=V_i^{-1/2}\sum_{u\text{ in block }i}y_u\,\xi_u(a)(-1)^{c(u)\cdot b_i},\qquad
  Z_i=\sqrt{w_i}\,X_i,\qquad Y=\sum_{i\le I}Z_i .
\]
Thus $\sqrt V\,Y$ is the sum of the displayed signs weighted by the center; we call $Y$
the \emph{score} of the simple label with respect to the center $y$. If $y_u$ is chosen
as the opposite of the sign of the bit at position $u$ of a fixed word
$y^{\circ}\in\{0,1\}^D$, a term $+1$ marks a disagreement with $y^{\circ}$, and
$\dist(w_\pi(\vartheta),y^{\circ})=\tfrac12(D+\sqrt D\,Y)$. Three probability models occur. In the \emph{label model} the
simple label is uniform and the shifts are read from the tables. In the
\emph{shift model}, which is used everywhere except in the last paragraph of the proof of
Proposition~\ref{prop:kolmogorov}, the seed $a$ and the color shifts $b_1,\dots,b_I\in\F^3$ are
independent and uniform; $\Ea$ and $\Eb$ denote expectation over the seed and over the
shifts. The \emph{reference model} of Section~\ref{sec:moments}, with independent initial
signs, serves to evaluate expectations over the seed. We use the following consequences of Section~\ref{sec:moments}.
\begin{enumerate}
\item[\textup{(S1)}] For a fixed seed, the $Z_i$ are independent; each $Z_i$ is a function of
the uniform $b_i\in\F^3$ and therefore takes each of its at most eight values with
probability at least $1/8$; and $\Eb Z_i=0$, because $\Eb(-1)^{c\cdot b_i}=0$ for
$c\ne0$.
\item[\textup{(S2)}] Let $g_1,\dots,g_h$ be functions of the seed of the form
$g_q=\Eb Q_q$, where $Q_q$ is a polynomial in the displayed signs, and let the degrees of
$Q_1,\dots,Q_h$ add up to at most $k$. Then $\Ea\prod_qg_q=\Es\prod_qg_q^{\sigma}$, where
$g_q^{\sigma}$ is the same expression in the reference model, with all $Q_q$ evaluated
at the same independent initial signs $\sigma$. Indeed, $\prod_qg_q$ is the average, over
independent copies of the shifts, one for each $q$, of the polynomial $\prod_qQ_q$ of
degree at most $k$, to which Lemma~\ref{lem:transfer} applies for each fixed choice of
the shifts.
\item[\textup{(S3)}] In the reference model, for any fixed shifts, the $X_i$ are
independent across blocks, since blocks have disjoint initial arrays, and satisfy
\eqref{eq:moments} with error $\epsilon_i$: a shift only replaces the coordinate $y_u$ of
the center by $y_u(-1)^{c(u)\cdot b_i}$.
\end{enumerate}
Summing over the $T$ blocks of each scale,
\begin{equation}\label{eq:Delta}
  \bar\epsilon:=\sum_iw_i\epsilon_i\le\frac{CTL^{k+2}}{D}\sum_n\sqrt n
  \le CM^{-1/2}L^{k+2}.
\end{equation}

\begin{proposition}\label{prop:kolmogorov}
For every center $y$, if $\vartheta$ is a uniformly random simple label, then
\[
  \sup_{x\in\mathbb R}\bigl|\Pr_{\vartheta}[Y\le x]-\Phi(x)\bigr|\le D^{-\eta'} .
\]
\end{proposition}

The proof occupies the next three subsections. It compares the characteristic function
$\psi(t)=\Ea\Eb\mathrm e^{\mathrm itY}$ in the shift model with
$\mathrm e^{-t^2/2}$, at low frequencies through a moment expansion whose average over the
seed is evaluated exactly by (S2), and at high frequencies through the smoothing effect
of the blocks of one scale, chosen depending on $t$. Put
\[
  S_2=\sum_i\Eb Z_i^2,\qquad H_3=\sum_i\Eb|Z_i|^3,\qquad
  \Gamma=|S_2-1|^{1/2}+H_3^{1/3}.
\]
These quantities depend on the seed. We have $\Gamma>0$ since $H_3=0$ forces $S_2=0$.

Lemma~\ref{lem:Gamma} shows that $\Gamma$ is small for most seeds, Lemma~\ref{lem:G}
expands the conditional characteristic function in powers of $t\Gamma$, and
Lemma~\ref{lem:Pj} evaluates the average of the coefficients over the seed.

\subsection{Low frequencies}

\begin{lemma}\label{lem:Gamma}
We have $\Ea\Gamma^{\ell}\le CT^{-\ell/6}$.
\end{lemma}

\begin{proof}
It suffices to bound $\Ea(S_2-1)^{\ell/2}$ and $\Ea H_3^{\ell/3}$, since
$\ell/2$ is even. The first expression has total degree at most $\ell$,
so (S2) transfers it to the reference model. There
the variables $F_i=\Eb Z_i^2$ are independent across blocks by (S3) and satisfy
$\Es F_i=w_i(1+O(\epsilon_i))$, so $\Es S_2=1+O(\bar\epsilon)$; moreover
$\Es|F_i-\Es F_i|^{j}\le Cw_i^{j}$ for $2j\le\ell$ by
Jensen's inequality and the bounded moments in \eqref{eq:moments}. In the expansion of
$\Es(S_2-\Es S_2)^{\ell/2}$ only terms in which every block occurs at least twice
survive. A term with multiplicities $j_1,\dots,j_h\ge2$ is bounded by
$C\prod_q\sum_iw_i^{j_q}\le C\prod_q(C/T)^{j_q-1}=CT^{h-\ell/2}$, and $h\le\ell/4$. Hence
$\Es(S_2-1)^{\ell/2}\le CT^{-\ell/4}+C\bar\epsilon^{\ell/2}\le CT^{-\ell/4}$. For the second term, first apply Jensen's inequality with weights $w_i$
and the shift distribution to obtain
\[
 H_3^{\ell/3}
 =\Bigl(\sum_i w_i\, w_i^{1/2}\Eb |X_i|^3\Bigr)^{\ell/3}
 \le \sum_i w_i^{1+\ell/6}\Eb X_i^\ell .
\]
Only the even moments on the right need to be transferred. By (S2), (S3)
and \eqref{eq:moments}, their expectations are bounded, so
$\Ea H_3^{\ell/3}\le C\max_i w_i^{\ell/6}\le CT^{-\ell/6}$.
\end{proof}

By (S1), the function
\[
  G(\zeta)=\mathrm e^{\zeta^2/2}\prod_i\Eb\mathrm e^{\mathrm i\zeta Z_i}
  =\mathrm e^{\zeta^2/2}\,\Eb\mathrm e^{\mathrm i\zeta Y}
  =\sum_{j\ge0}P_j\zeta^{j}
\]
is an entire function of $\zeta\in\mathbb C$ for every seed, with coefficients $P_j$
depending on the seed.

\begin{lemma}\label{lem:G}
There are absolute constants $c_0,C_0>0$ such that $|G(\zeta)|\le C_0$ for
$|\zeta|\le c_0/\Gamma$. Consequently $|P_j|\le C_0(\Gamma/c_0)^{j}$, and for real $t$
\begin{equation}\label{eq:truncation}
  \Bigl|\prod_i\Eb\mathrm e^{\mathrm itZ_i}-\mathrm e^{-t^2/2}\sum_{j<\ell}P_jt^{j}\Bigr|
  \le C|t\Gamma|^{\ell}.
\end{equation}
\end{lemma}

\begin{proof}
Take $c_0=1$. For $|\zeta|\le1/\Gamma$, (S1) gives
$|Z_i|^3\le8\Eb|Z_i|^3\le8\Gamma^3$, so $|\zeta Z_i|\le2$.
Writing $v_i=\Eb Z_i^2$, Taylor expansion and $\Eb Z_i=0$ give
\[
 \mathrm e^{\zeta^2v_i/2}\Eb\mathrm e^{\mathrm i\zeta Z_i}
 =1+O\bigl(|\zeta|^3\Eb|Z_i|^3\bigr).
\]
Indeed, the quadratic terms cancel and $|\zeta|^4v_i^2\le
\Eb|\zeta Z_i|^4\le2\Eb|\zeta Z_i|^3$. Multiplying and using
$|1+u|\le\mathrm e^{|u|}$ yields
\[
 |G(\zeta)|\le\exp\bigl(|\zeta|^2|1-S_2|/2+C|\zeta|^3H_3\bigr)
 \le\exp(1/2+C).
\]

Cauchy's estimates bound $P_j$. For real $t$ with $|t\Gamma|\le c_0/2$ the left-hand
side of \eqref{eq:truncation} is at most $\sum_{j\ge\ell}|P_jt^{j}|\le
2C_0(|t|\Gamma/c_0)^{\ell}$. For $|t\Gamma|>c_0/2$ the product has modulus at most $1$
and the sum is at most $C_0\sum_{j<\ell}(|t|\Gamma/c_0)^{j}$, and both are at most
$C|t\Gamma|^{\ell}$.
\end{proof}

\begin{lemma}\label{lem:Pj}
We have $P_0=1$, $P_1=0$, and $|\Ea P_j|\le C(\bar\epsilon+D^{-1})$ for $2\le j<\ell$.
\end{lemma}

\begin{proof}
From $G(\zeta)=\mathrm e^{\zeta^2/2}\Eb\mathrm e^{\mathrm i\zeta Y}$,
\[
  P_j=\sum_{2h+r=j}\frac{\mathrm i^{r}}{2^{h}h!\,r!}\,\Eb Y^{r} .
\]
This gives $P_0=1$ and $P_1=\mathrm i\,\Eb Y=0$. By (S2), $\Ea\Eb Y^{r}$ equals the
moment $\mu_r$ of $Y$ in the reference model, averaged over the shifts. If $\mu_r$ is
replaced by the moment $\mathrm g_r$ of the standard normal law, the same linear
combination is the coefficient of $\zeta^{j}$ in
$\mathrm e^{\zeta^2/2}\mathrm e^{-\zeta^2/2}$, which is $0$ for $j\ge1$. Hence
$|\Ea P_j|\le C\max_{r\le j}|\mu_r-\mathrm g_r|$. Let $Y^{0}=\sum_i\sqrt{w_i}X_i^{0}$
with independent $X_i^{0}$ as in Proposition~\ref{prop:moments}.
This is a sum of $D$ independent uniform signs with coefficients
$y_u/\sqrt V$. Thus $|\E(Y^{0})^{r}-\mathrm g_r|\le C/D$.
Indeed, replacing the signs by independent standard normals changes only
terms with even multiplicities and at least one multiplicity of four or more.
There are $O_r(D^{r/2-1})$ such terms, each $O_r(D^{-r/2})$.
By (S3) both $\mu_r$ and $\E(Y^{0})^{r}$ expand
into products of block moments over patterns of multiplicities; patterns in which
some block occurs exactly once vanish in both. For multiplicities $r_1,\dots,r_h\ge2$, replacing the
block moments one at a time changes the product by at most
$C\sum_q\epsilon_{i_q}$ times $\prod_qw_{i_q}^{r_q/2}$. Summing over the blocks and
using $\sum_iw_i^{r_q/2}\le1$ and $w_i^{r_q/2}\le w_i$ gives
$|\mu_r-\E(Y^{0})^{r}|\le C\bar\epsilon$.
\end{proof}

Let $t_0=C_1\sqrt{\ln M}$ with a constant $C_1$ fixed in Lemma~\ref{lem:high}. Combining
\eqref{eq:truncation} with Lemmas~\ref{lem:Gamma} and~\ref{lem:Pj},
\[
  \bigl|\psi(t)-\mathrm e^{-t^2/2}\bigr|\le
  C|t|^{\ell}\,\Ea\Gamma^{\ell}
  +\mathrm e^{-t^2/2}\sum_{2\le j<\ell}|\Ea P_j|\,|t|^{j},
\]
and therefore
\begin{equation}\label{eq:low}
  \int_{-t_0}^{t_0}\Bigl|\frac{\psi(t)-\mathrm e^{-t^2/2}}{t}\Bigr|\,dt
  \le C\bigl(t_0^{\ell}T^{-\ell/6}+\bar\epsilon+D^{-1}\bigr).
\end{equation}

\subsection{High frequencies}

Let $n_{\min}$ be the smallest scale, so that $n_{\min}\le2L^{\varkappa}$, and let
$t_1=\sqrt{D/(750 B^4 n_{\min})}$.

\begin{lemma}\label{lem:high}
If $C_1$ is large enough, then $|\psi(t)|\le CT^{-\ell/2}+M^{-2}$ for
$t_0\le|t|\le t_1$.
\end{lemma}

\begin{proof}
For a scale $n$ let $\bar{\mathsf m}_{2,n}$ and $\bar{\mathsf m}_{4,n}$ be the averages of $\Eb X_i^2$ and $\Eb X_i^4$ over
the $T$ blocks of the scale. By (S2) and (S3), $\Ea \bar{\mathsf m}_{2,n}=1+O(\epsilon_n)$ and
$\Ea \bar{\mathsf m}_{4,n}\le3+O(\epsilon_n)$, and the central $\ell$th moments of $\bar{\mathsf m}_{2,n}$ and $\bar{\mathsf m}_{4,n}$ over
the seed are those of averages of $T$ independent variables with bounded moments, hence
at most $CT^{-\ell/2}$; this uses moments of the displayed signs of degree
$4\ell=k$. By Markov's inequality, $\bar{\mathsf m}_{2,n}\ge1/2$ and $\bar{\mathsf m}_{4,n}\le4$ except on a set of seeds of
probability at most $CT^{-\ell/2}$.

Fix a seed outside this set and a block $i$ of scale $n$, and let $X_i'$ be an
independent copy of $X_i$ under $\Eb$. For real $v$, using
$\cos x\le1-x^2/2+x^4/24$, $\Eb(X_i-X_i')^2=2\Eb X_i^2$ and
$\Eb(X_i-X_i')^4=2\Eb X_i^4+6(\Eb X_i^2)^2\le8\Eb X_i^4$,
\[
  \bigl|\Eb\mathrm e^{\mathrm ivX_i}\bigr|^2=\Eb\cos\bigl(v(X_i-X_i')\bigr)
  \le1-v^2\,\Eb X_i^2+\tfrac13v^4\,\Eb X_i^4 .
\]
For $t_0\le |t|\le t_1$ choose the largest scale $n\le D/(750 B^4 t^2)$.
Put $v_i=t\sqrt{w_i}$ and $u=t^2d_n/V$. On this scale
$u\le v_i^2\le B^2u$ and $B^4u\le1/16$ since $d_n\le46.2\,n$.
Using $1+x\le\mathrm e^x$ in the last display gives
\[
 \prod_{i:\,n_i=n}|\Eb\mathrm e^{\mathrm itZ_i}|^2
 \le\exp\bigl(-Tu\bar{\mathsf m}_{2,n}
        +\tfrac13 TB^4u^2\bar{\mathsf m}_{4,n}\bigr)
 \le\exp(-5Tu/12).
\]
If $n=M$, then $Tu\ge 3.5\,TMt^2/(B^2D)\ge ct_0^2$.
Otherwise $2n>D/(750 B^4t^2)$, so $u\ge c$ and $Tu\ge cT$.
Bounding the factors of all other blocks by $1$,
\[
  |\psi(t)|\le\Ea\prod_{i\text{ of scale }n}\bigl|\Eb\mathrm e^{\mathrm itZ_i}\bigr|
  \le CT^{-\ell/2}+\exp\bigl(-c\min(t_0^2,T)\bigr),
\]
and the last term is at most $M^{-2}$ if $C_1$ is large. The seed is averaged
separately for each $t$; no uniformity in $t$ is needed.
\end{proof}

\subsection{Proof of Proposition~\ref{prop:kolmogorov}}

In the shift model $Y$ has mean zero by (S1). By Esseen's smoothing inequality~\cite{Esseen},
in the form of~\cite[Chapter~XVI, Section~3, Lemma~2, p.~538]{Feller},
\[
  \sup_x\bigl|\Pr[Y\le x]-\Phi(x)\bigr|\le
  \frac1\pi\int_{-t_1}^{t_1}\Bigl|\frac{\psi(t)-\mathrm e^{-t^2/2}}{t}\Bigr|\,dt
  +\frac{24}{\pi\sqrt{2\pi}\,t_1}.
\]
On $|t|\le t_0$ we use \eqref{eq:low}. On $t_0\le|t|\le t_1$ we use
Lemma~\ref{lem:high} and $\mathrm e^{-t_0^2/2}\le M^{-2}$, which bound the integral over this range by
$C(T^{-\ell/2}+M^{-2})\ln M$. Altogether the Kolmogorov distance in the shift model is at
most
\[
  C\Bigl(t_0^{\ell}T^{-\ell/6}+\bar\epsilon+D^{-1}+(T^{-\ell/2}+M^{-2})\ln M
  +\sqrt{n_{\min}/D}\Bigr).
\]
Recall that $D^{-\eta'}\ge cM^{-(1+\gamma)\eta'}$ with $(1+\gamma)\eta'<1/2$. By \eqref{eq:Delta},
$\bar\epsilon\le CM^{-1/2}L^{k+2}$; the term $t_0^{\ell}T^{-\ell/6}$ is at most $CM^{-2}L^{\ell}$ because
$\gamma\ell/6>2$; and $\sqrt{n_{\min}/D}\le CL^{\varkappa/2}M^{-1/2}$. Hence the distance
is $o(D^{-\eta'})$.

It remains to replace the uniform shifts by those of the tables. For a fixed seed and
fixed values of two coordinates of the shifts, each event $\{Y\ge x\}$ or $\{Y>x\}$ is a
threshold test in the remaining coordinate. Replacing the three coordinates one at a
time by \eqref{eq:shift}, with independent uniform indices, changes the probability of
such an event by at most $\epsilon_{\mathrm{tab}}$ each time, by
Lemma~\ref{lem:tables}. Since $J>(1+\gamma)/\gamma$, we have
$3\epsilon_{\mathrm{tab}}=o(D^{-1/2})$, which completes~the~proof. \qed

\subsection{Binomial tails and the proof of Proposition~\ref{prop:label}\textup{(iii)}}

Let $\Sigma_N$ denote a sum of $N$ independent uniform signs, so that
$q_N=\Pr[\Sigma_N\ge2R+2-N]$ with $R=R(N)$.

\begin{lemma}\label{lem:tail}
Let $x_N=(2R+2-N)/\sqrt N$. For all sufficiently large $N$,
\[
 x_N\le\sqrt{2\beta\ln N},\qquad
 q_N\le\tailPhi(x_N)\bigl(1+C\sqrt{(\ln N)/N}\bigr).
\]
\end{lemma}

\begin{proof}
The first bound follows from Hoeffding's inequality when $x_N>0$, since
$q_N\ge N^{-\beta}$. Put $P(j)=\Pr[\Sigma_N=j]$ and $p=N\bmod 2$.
The central binomial bound from Wallis' product gives
$P(p)\le\sqrt{2/(\pi(N+p))}$, using $P(1)=\Pr[\Sigma_{N+1}=0]$ for odd $N$.
For $p<j\le N$ of the same parity,
\[
 \frac{P(j)}{P(j-2)}=\frac{1-u}{1+u}\le\exp(-2u),
 \qquad u=\frac{j-1}{N+1}.
\]
Multiplication yields $P(j)\le P(p)\exp(-(j^2-p^2)/(2(N+1)))$.
By symmetry and $\ln(1+1/N)\ge1/(N+1)$ we therefore have
$P(j)\le(2/\sqrt N)\phi(j/\sqrt{N+1})$ for every integer $j$.

Write $x=x_N$, $\lambda=\sqrt{N/(N+1)}$ and $h=2/\sqrt{N+1}$.
For the unimodal density $\phi$, the left endpoint sum on $[\lambda x,\infty)$
with mesh $h$ exceeds the integral by at most $h$ times the maximum density
there, by summing the decreases on the descending part. Thus
\[
 q_N\le\lambda^{-1}\bigl(\tailPhi(\lambda x)+h\phi((\lambda x)_+)\bigr),
 \qquad v_+=\max(v,0).
\]
For $x\le0$, use $\tailPhi(\lambda x)\le\tailPhi(x)$ and $\tailPhi(x)\ge1/2$.
For $x>0$, the bound on $x$ gives $\phi(\lambda x)\le2\phi(x)$ for large $N$,
and $\tailPhi(\lambda x)-\tailPhi(x)\le x\phi(\lambda x)/N$.
Finally $\phi(x)\le C(1+x)\tailPhi(x)$ for $x\ge0$, by integrating over
$[x,x+1/(1+x)]$. These bounds prove the claim.
\end{proof}

\begin{proof}[Proof of Proposition~\ref{prop:label}\textup{(iii)}]
Let $\pi$ be regular; we show that it is good. Let $A\le N\le A+A^{1/2-\eta-\tau}$, $R=R(N)$, and let
$y\in\{0,1\}^{A}$. For a uniformly random label
$\theta=(\vartheta_1,\dots,\vartheta_\nu)$ and $h\le\nu$ let $Y^{(h)}$ be the score of $\vartheta_h$
(Proposition~\ref{prop:kolmogorov}) with respect to the center opposite in sign to the
$h$th segment of length $D$ of $y$, so that a term $+1$ marks a disagreement with $y$.
The scores $Y^{(1)},\dots,Y^{(\nu)}$ are
independent, and the number of disagreements between $W_\pi(\theta)$ and $y$ is
$\tfrac12(A+\sqrt D\sum_hY^{(h)})$. Hence $y$ excludes $\theta$ if and only if
\[
  \nu^{-1/2}\sum_{h\le\nu}Y^{(h)}\ \ge\ x_A:=\frac{2R(N)+2-A}{\sqrt A}
\]
(note that $R(N)$, not $R(A)$, appears in $x_A$).

It remains to bound the probability of this event from below by $q_N(1-N^{-\eta})$. Applying a Kolmogorov bound $\delta$ to the whole word at once would give only an additive
error $\delta$ in this probability, which is useless unless $\delta$ is small compared
with $q_NN^{-\eta}$. Instead the $\nu$ scores are coupled with
independent normal variables in such a way that each score dominates its normal
partner except when the partner is in its extreme upper tail; conditionally on the sum
of the normal variables this exception is unlikely.

\emph{Coupling.} Let $F_h$ be the distribution function of $Y^{(h)}$ and
$\delta=D^{-\eta'}$, so that $|F_h-\Phi|\le\delta$ by
Proposition~\ref{prop:kolmogorov}. Let $\omega_1,\dots,\omega_\nu$ be independent and
uniform on $(0,1)$, let $G_h=\Phi^{-1}(\omega_h)$, and realize $Y^{(h)}$ as
$F_h^{-1}(\omega_h+\delta\bmod1)$, where
$F_h^{-1}(v)=\inf\{x:F_h(x)\ge v\}$. If $\omega_h<1-\delta$, then every $x<G_h$ has
$F_h(x)\le\Phi(x)+\delta<\omega_h+\delta$, so $Y^{(h)}\ge G_h$. Let
$\bar G=\nu^{-1/2}\sum_hG_h$, a standard normal variable, let
$U_N=\sqrt{2(\beta+1)\ln N}$ and $g_\delta=\Phi^{-1}(1-\delta)$. On the event that
$x_A\le\bar G\le U_N$ and all $G_h<g_\delta$, $y$ excludes $\theta$. Conditionally
on $\bar G=g$, each $G_h$ is normal with mean $g/\sqrt\nu$ and variance $1-1/\nu$. Since
$D\ge N/(2\nu)$, we have $g_\delta\ge(1-o(1))\sqrt{2\eta'\ln N}$, which exceeds
$U_N/\sqrt\nu=\sqrt{2((\beta+1)/\nu)\ln N}$ by the choice of $\nu$, and for $g\le U_N$
\[
  \Pr[G_h\ge g_\delta\mid\bar G=g]\le
  \exp\Bigl(-\tfrac12\bigl(g_\delta-U_N/\sqrt\nu\bigr)^2\Bigr)
  \le N^{-(\sqrt{\eta'}-\sqrt{(\beta+1)/\nu}-o(1))^2}\le N^{-\eta-c_1}
\]
for some constant $c_1>0$, by the choice of $\nu$. Hence the fraction of excluded labels is
at least
\begin{equation}\label{eq:coupled}
  \bigl(\tailPhi(x_A)-\tailPhi(U_N)\bigr)\bigl(1-\nu N^{-\eta-c_1}\bigr),
\end{equation}
where $\tailPhi(U_N)\le N^{-\beta-1}\le q_N/N$.

\emph{Moving the threshold.} Let $x_N$ be as in Lemma~\ref{lem:tail}. Since
$0\le N-A\le A^{1/2-\eta-\tau}$,
\[
  0\le x_A-x_N=(2R+2)\Bigl(\frac1{\sqrt A}-\frac1{\sqrt N}\Bigr)+\sqrt N-\sqrt A
  \le CN^{-\eta-\tau}.
\]
On $[x_N,x_A]$ the density is at most $\phi((x_N)_+)\le
C(1+\sqrt{\ln N})\tailPhi(x_N)$ by the estimates in Lemma~\ref{lem:tail}. Hence

\[
  \tailPhi(x_A)\ge\tailPhi(x_N)\bigl(1-CN^{-\eta-\tau}\sqrt{\ln N}\bigr)
  \ge q_N\bigl(1-\tfrac13N^{-\eta}\bigr)
\]
by Lemma~\ref{lem:tail} and $\eta<1/2$. Inserting this into \eqref{eq:coupled} gives a
fraction of at least $q_N(1-N^{-\eta})$ excluded labels, which is \eqref{eq:exclusion}.
Since $\pi$ is regular with probability $1-o(1)$, this proves
Proposition~\ref{prop:label}(iii), and with it Proposition~\ref{prop:label} and
Theorem~\ref{thm:hard}.
\end{proof}

\subsection{Reduction to five occurrences}\label{ssec:five}

We prove the hardness part of Theorem~\ref{thm:five}. A reply can disagree
with itself on copies of a bit. An odd number of copies ensures a nonzero
weight, and near the midpoint we can tolerate a constant factor change in
standard deviation. We adapt Mizohata's relation and cycles~\cite[Sections~7--9]{MizB},
using the disjoint pair gates to supply all extra local bits from the word itself.

Take the formula of Section~\ref{ssec:formula} with $N_0$ variables of
the prescribed parity and $e<\eta<1/2$. Select the $H_0\ge N_0/2000$
pair gates in the last layers of the blocks. Their triples $(X,Y,Z)$ are
disjoint and satisfy $Z=X\oplus Y$. All three positions are displayed,
since every block has at least two layers for large $M$.

Give each old variable 21 external copies. Use a different copy for each
literal occurrence. In a cyclic ordering of the old variables add a clause
$(x\vee\neg x\vee y)$ for each consecutive pair $x,y$, using three fresh
copies from their allotments to ensure connectivity. For each selected gate
make $t=42000$ disjoint copies of Mizohata's nine-variable relation.
It has three triples $A',B',P'$, constant within each triple, with common
bits satisfying $P'=A'\oplus B'$. Its twelve clauses have distinct
supports, one variable of each triple per clause, and use every variable
twice with each sign. In the numbering of~\cite{MizB}, the triples are
$(0,4,7),(1,5,8),(2,3,6)$. The graph joining variables that share a clause
contains the cycle $0,1,2,7,8,3,4,5,6,0$.

Place each set of 21 external copies on a directed cycle. Assign the
$21N_0$ edges to distinct relations, using a multiple of three relations
per gate, possible since $tH_0\ge21N_0$ and $3\mid t$.
Call an assigned relation used and all others unused. On edge $u\to v$ use
\[
 (\neg u\vee v\vee P'_1),\qquad(\neg u\vee v\vee\neg P'_2).
\]
Since $P'_1=P'_2$ already, the edge enforces $u\Rightarrow v$ and each
cycle is constant. For each gate put its $t$ triples $A'$ and a reserved
triple of external copies of $X$ on a cycle. For successive triples $U,U'$
add $(\neg U_1\vee U'_2\vee U'_3)$. Do the same with $B'$ and $Y$.
These cycles now force the three groups of local bits to equal $X,Y,Z$,
respectively. Thus solutions correspond bijectively.

Every variable has two occurrences of each sign plus at most one other
occurrence. In each unused relation fill the three $P'$ positions by one
clause with both signs. In used relations group the spare $P'_3$ positions
by threes within each gate and do the same. Each old variable has
$f\ge21-10-3-3=5$ spare external copies. Their total $F$ is divisible
by three since the allocations each used a multiple of three copies in
total. Choose $F/3$ disjoint pairs of copies of equal bits, possible since
$\lfloor f/2\rfloor\ge f/3$. Use each pair with opposite signs in a clause
with one remaining spare copy. All these clauses hold automatically.
Complement variables as needed to give three positive and two negative
occurrences, undoing the same flips on the reply.

The clauses wholly on external copies use disjoint positions. The
external cycle clauses each use a different local bit. All other supports
are distinguished by their triple types and positions. After deleting
one variable each external cycle and each nine-variable relation remains
connected. At most one link in the ordering of old variables and at most
one edge in each triple cycle is lost. Thus every relation still connects
to the external copies, which remain connected to one another. Every
damaged clause retains two neighbors. If deleting a clause disconnected the graph,
one component would contain just one of its three neighbors $v$.
That component contains another vertex since $v$ occurs five times.
Deleting $v$ in the original graph would then disconnect it as well.

The new length $N=21N_0+9tH_0$ has the prescribed parity and is
$\Theta(A)$. Each displayed bit has either 21 or $21+3t$ copies.
Sum the reply signs on the copies of bit $u$ to get $y_u$, so
$1\le |y_u|\le B=21+3t$. Condition on $\pi$ regular for this bound,
an event of probability $1-o(1)$ by Section~\ref{sec:moments}. Let $S$ be the signed agreement on these positions,
computed for any label by weighting its word signs by $y_u$. With
$V=\sum_u y_u^2\asymp N$, the distribution of $S/\sqrt V$ over labels
has Kolmogorov distance at most $\nu D^{-\eta'}$ from the standard normal
law. Indeed, apply Proposition~\ref{prop:kolmogorov} to each independent
segment, replacing its normalized score by a standard normal one at a
time. Convolution does not increase Kolmogorov distance.

Exclude a label when $S+21(N_0-A)<N-2R(N)$. A successful reply cannot
exclude the true label. Since $|s_N|=o(N^{1/2-e})$ and
$N_0-A\le A^{1/2-\eta-\tau}$, every reply excludes a fraction at least
$1/2-o(N^{-e})$. Also $p_N=1/2+o(N^{-e})$ by the maximum binomial point
mass. Thus the gap between this fraction and the probability of excluding
the true label is $\Omega(N^{-e})$. The deletion argument of
Lemma~\ref{lem:deletion} with $N^3$ trials, followed by the same isolation
step, proves the implication. For the converse apply the amplified search
in Section~\ref{sec:reduction}, using $p_N\to1/2$.

\section{Sampling and Its Limits}\label{sec:sampler}

We first prove Theorem~\ref{thm:sampler}. We sample independently on
disjoint triples and expand the success probability in the Fourier basis.
The terms on a single triple give a gain for every solution, and the
remaining nonconstant terms cost at most half the total gain.
In this section assignments and answers are sign
vectors in $\{\pm1\}^{N}$ with $+1$ for true, which is opposite to the convention
$x\mapsto(-1)^x$ of Sections~\ref{sec:setting}--\ref{sec:distribution}. We write $n=N-1$
(no longer a scale), $R=R(N)$, $s=s_N=2R-N+1$ and $z=z_N=|s|/\sqrt n$.
Since $b_N\ge N^{-\beta}$, Hoeffding's inequality gives
$|s|\le\sqrt{2\beta N\ln N}$, so $z\le C\sqrt{\ln N}$.

\subsection{Fourier coefficients of the success event}

For an answer $y$ and a target $w$ let $g_i=y_iw_i$ be the agreement signs; the answer is
within distance $R$ of $w$ if and only if at most $R$ of the $g_i$ equal $-1$. Let $f$
be the indicator of this event as a function of $g\in\{\pm1\}^{N}$. It is symmetric, so
its Fourier coefficient at a set of $d$ coordinates depends only on $d$; call it
$\hat f_d$. These coefficients, and the fact that $\hat f_2$ vanishes at the odd midpoint,
appear in the single-clause analysis of Mizohata~\cite{MizA}. We have $\hat f_0=p_N$, and, as a function of $y$, the success
indicator $f(y\circ w)$, where $y\circ w=(y_iw_i)_i$, has the coefficient $\hat f_{|E|}\prod_{i\in E}w_i$ at the set $E$.

\begin{lemma}\label{lem:fourier}
For $d\ge1$ we have $\hat f_d=\alpha\,r_{d-1}$, where $\alpha=2^{-N}\binom nR$ and
\[
  r_0=1,\qquad r_1=-\frac sn,\qquad
  r_{j+1}=\frac{-s\,r_j-j\,r_{j-1}}{n-j}\quad(1\le j<n).
\]
In particular $\hat f_1=\alpha$, $\hat f_2=-\alpha s/n$ and
$\hat f_3=\alpha(z^2-1)/(n-1)$. Moreover, for all sufficiently large $N$,
$c\,b_N(1+z)/\sqrt N\le\alpha\le C\,b_N(1+z)/\sqrt N$.
\end{lemma}

\begin{proof}
Let $E$ be a set of $d\ge1$ coordinates and $i_0\in E$. Averaging over $g_{i_0}$ first,
$\hat f_d$ is half the expectation, over the other $n$ signs, of
$\prod_{i\in E\setminus\{i_0\}}g_i$ on the event that exactly $R$ of them equal $-1$,
since $f$ changes with $g_{i_0}$ exactly on this event. The event has probability
$2^{-n}\binom nR$, so $\hat f_d=\alpha r_{d-1}$, where $r_j$ is the conditional
expectation of a product of $j$ of the $n$ signs given that exactly $R$ are negative.
Under this conditioning the $n$ signs sum to $n-2R=-s$. Multiplying the sum by a
product of $j$ signs and taking expectations gives $-s\,r_j=j\,r_{j-1}+(n-j)\,r_{j+1}$,
which is the recurrence, and $r_2=(s^2-n)/(n(n-1))$.

Replacing $R$ by $n-R$ interchanges $p_N$ and $q_N$, preserves $\alpha$
and negates $s$. For the last statement we may therefore take $s\ge0$,
so $b_N=q_N$. Write $\alpha=\frac{N-R}{N}P(R)$ with
$P(h)=\Pr[\Bin(N,1/2)=h]$, and note that $1/3\le(N-R)/N\le1$ for large $N$, since
$s\le\sqrt{2\beta N\ln N}$. For $1\le h\le N-R$,
\[
  \frac{P(R+h)}{P(R)}=\prod_{i=1}^{h}\frac{N-R-i+1}{R+i}
  =\prod_{i=1}^{h}\Bigl(1-\frac{s+2i-2}{R+i}\Bigr).
\]
The factors are at most $\exp(-(s+2i-2)/N)$, so
$q_N/P(R)\le\sum_{h\ge1}\exp(-(sh+h^2-h)/N)\le C\sqrt N/(1+z)$. For
$h\le\sqrt N/(1+z)$ the product is at least a positive constant, since
$(sh+h^2)/N\le2$, $R+i\ge N/2$ and each factor is at least $1/2$ for large $N$; hence $q_N/P(R)\ge c\sqrt N/(1+z)$.
\end{proof}

We will need the following uniform bound when a set meets $j$ triples.
The parity factor retains the cancellation at $s=0$.

\begin{lemma}\label{lem:rbounds}
Fix $j\ge2$ with $6j\le n/3$. Put $x=\sqrt{(z^2+j)/n}$ and
$\rho=\min(1,z)$. For $0\le k\le6j$,
\[
 |r_k|\le(4x)^k\eta_k,\qquad
 \eta_k=\begin{cases}1&\text{if $k$ is even},\\ \rho&\text{if $k$ is odd}.\end{cases}
\]
\end{lemma}

\begin{proof}
The cases $k=0,1$ follow from $|s|/n\le x\rho$. For $1\le k<6j$ we have
$\rho\eta_k\le\eta_{k+1}=\eta_{k-1}$ and $k/n\le6x^2$.
Substitution in the recurrence of Lemma~\ref{lem:fourier} gives the induction
step since $\frac32(1/4+6/16)<1$.
\end{proof}

\subsection{Tilted product laws}

The sampler selects $t=\lfloor\mu_0N\rfloor$ pairwise disjoint triples of variables, for
a constant $0<\mu_0\le1/20$ chosen below, answers on each selected triple independently
according to a law described by its density with respect to the uniform law on
$\{\pm1\}^3$, and answers uniformly at random elsewhere. Let $\varepsilon_1\in(0,1/6]$ be a
rational constant, also chosen below.

\emph{Clause law.} It is used when $s\ne0$, on the three variables of a clause. Let
$u_1,u_2,u_3$ be the values of the three literals of the clause under the answer, as
signs. The density is
\begin{equation}\label{eq:clauselaw}
  1+\varepsilon_1\,|\hat f_3|\sum_{\varnothing\ne E\subseteq\{1,2,3\}}
  \frac{(-1)^{|E|+1}}{\hat f_{|E|}}\prod_{i\in E}u_i .
\end{equation}
By Lemma~\ref{lem:fourier}, $|\hat f_3/\hat f_1|=|z^2-1|/(n-1)$ and
$|\hat f_3/\hat f_2|=|n-s^2|/((n-1)|s|)\le1$ for $s\ne0$, so for large $N$ the seven coefficients
have absolute values adding up to at most $6\varepsilon_1\le1$ and \eqref{eq:clauselaw} is a
probability density. Here $\hat f_3\ne0$ because $|1-z^2|\ge\varepsilon_0$.

\emph{Parity law.} It is used on the three variables of a parity quartet. Every
satisfying assignment $w$ has the same product $w_1w_2w_3=\chi\in\{\pm1\}$ on the triple,
which is read off from the quartet. The density is
$1+\varepsilon_1\,\chi\operatorname{sgn}(\hat f_3)\,y_1y_2y_3$.

Let the answer be drawn in this way and let $w$ be a satisfying assignment. The
probability that the answer is within distance $R$ of $w$ is the sum, over all sets $E$
of coordinates, of the Fourier coefficient of the answer density at $E$ times
$\hat f_{|E|}\prod_{i\in E}w_i$. The density is a product over the selected triples, so
its coefficient at $E$ vanishes unless $E$ is contained in the union of the triples, and
it is then the product, over the selected triples that meet $E$, of the coefficient of
the density of that triple at its intersection with $E$.
The empty set contributes $p_N$.

\emph{Sets within one triple.} For a clause law, the literal values $\omega_i$ of the
clause under $w$ are not all $-1$, and the sets $E$ within the triple contribute
\[
  \varepsilon_1\,|\hat f_3|\sum_{E\ne\varnothing}(-1)^{|E|+1}\prod_{i\in E}\omega_i
  =\varepsilon_1\,|\hat f_3|\Bigl(1-\prod_{i\le3}(1-\omega_i)\Bigr)=\varepsilon_1\,|\hat f_3| ,
\]
the signs of the literals canceling between $u_i$ and $w_i$. For a parity law the
contribution is $\varepsilon_1\,\chi\operatorname{sgn}(\hat f_3)\hat f_3\,w_1w_2w_3
=\varepsilon_1\,|\hat f_3|$. The total over the triples is
\begin{equation}\label{eq:firstorder}
  t\,\varepsilon_1\,|\hat f_3|=t\,\varepsilon_1\,\alpha\,\frac{|z^2-1|}{n-1}
  \ \ge\ c\,\mu_0\varepsilon_1\,\alpha\,(1+z)^2,
\end{equation}
with $c>0$ depending on $\varepsilon_0$, since $|z^2-1|\ge\varepsilon_0(1+z)^2/9$ for
$z\le2$ and $|z^2-1|\ge(1+z)^2/3$ for $z>2$.

\emph{Sets meeting $j\ge2$ triples.} Fix $j\le t$, so $6j\le n/3$
for large $N$. Use $x,\rho,\eta_k$ from Lemma~\ref{lem:rbounds}.
Let $a_h$ be the largest absolute coefficient of degree $h$ in a single
triple density divided by $\varepsilon_1$, and set $B_h=(n/j)x^h a_h$.
Both laws give $a_1\le2x^2$, $a_3\le1$, $a_2\le1$ and $\rho a_2\le2x$.
Indeed, for the clause law the last bound follows from
$a_2=|n-s^2|/((n-1)|s|)$, distinguishing $z\le1$ and $z>1$.
The parity law has $a_1=a_2=0$. Hence
\[
 \max(B_1,\rho B_2,B_3)\le 2nx^3/j=2x(1+z^2/j).
\]
This is bounded since $nx^3/j\le C(z^3/\sqrt n+\sqrt{j/n})$ and
$z\le C\sqrt{\ln N}$. Also $B_2\le2$ when $z\le1$, so each $B_h$ is bounded.

At most $\binom tj7^j\le(C\mu_0 n/j)^j$ sets contribute. If a set meets the
triples in $h_1,\ldots,h_j$ coordinates and $d=\sum_i h_i$, its absolute
contribution times this count is at most
\[
 \alpha(C\mu_0\varepsilon_1)^j\,\frac{\eta_{d-1}}{x}\prod_{i=1}^j B_{h_i},
\]
by Lemma~\ref{lem:rbounds}, absorbing $4^{d-1}$ into $C^j$.
A factor $B_1$ or $B_3$ cancels the denominator $x$ at a cost of at most
$2(1+z)^2$. If every $h_i=2$, then $d$ is even and $\eta_{d-1}=\rho$
allows the same estimate with $\rho B_2$. Summing the resulting geometric
bound over $j\ge2$ gives at most $C\alpha(1+z)^2(\mu_0\varepsilon_1)^2$
in absolute value,
provided $C\mu_0\varepsilon_1\le1/2$. Comparing with \eqref{eq:firstorder} and choosing
$\mu_0\varepsilon_1$ small enough, depending on $\varepsilon_0$, we conclude that the answer is
within distance $R$ of $w$ with probability at least
\begin{equation}\label{eq:gain}
  p_N+c\,\mu_0\varepsilon_1\,\alpha\,(1+z)^2\ \ge\ p_N+c'\,b_N\frac{(1+z)^3}{\sqrt N},
\end{equation}
by Lemma~\ref{lem:fourier}.

\subsection{Proof of Theorem~\ref{thm:sampler}}

In case (a) every variable occurs in some clause, so $\varphi$ has at least $N/3$ clauses, and each
clause shares a variable with at most $3(\Delta-1)$ others. A greedy scan therefore finds
at least $N/(9\Delta)$ pairwise disjoint clauses; the sampler uses
$\lfloor\mu_0N\rfloor$ of them with clause laws, provided $\mu_0\le1/(9\Delta)$. In case (b)
the sampler lists the parity quartets of $\varphi$ and selects a maximal family of
pairwise disjoint quartets greedily; it has at least $\mu N/3$ members, because, by
maximality, each of the $\mu N$ pairwise disjoint quartets given by the hypothesis shares
a variable with a selected quartet, and the three variables of a selected quartet meet at
most three of them. The sampler uses
$\lfloor\mu_0N\rfloor$ of them with parity laws, provided $\mu_0\le\mu/3$. The values of
the densities are rational numbers computable in polynomial time, and the values on each
selected triple are sampled from $2N$ random bits with an error of at most $2^{3-2N}$ in total variation. The resulting total
error $N\cdot2^{3-2N}$ is negligible compared with the gain in \eqref{eq:gain}, which is at least
$cN^{-\beta-1/2}$. \qed

\subsection{The odd midpoint without quartets}

We use the all-true clause score of Mizohata~\cite{MizA} in a different
distribution. We combine
the clause products with individual literals so that the resulting score is
nonnegative on every solution. Write $t_i(w)$ for the number of clauses with
exactly $i$ true literals under $w$.

\begin{proposition}\label{prop:odd}
At the odd midpoint a randomized polynomial-time algorithm attains a gain
of at least $c_\Delta N^{-3/2}$ over $1/2$ on every satisfiable strict
3-CNF of maximum occurrence $\Delta$, for fixed $\Delta$ and large $N$.
On uniquely satisfiable inputs with $m\le(2-\epsilon)N$ clauses, a second
algorithm attains a gain of at least $c_{\Delta,\epsilon}N^{-1/2}$ for fixed
$\epsilon>0$. This includes $\Delta\le5$, since $3m\le\Delta N$.
\end{proposition}

\begin{proof}
For a literal $\ell$ write $\ell(w)$ for its sign and put
$T_C(w)=\prod_{\ell\in C}\ell(w)$. Given a multiset $U$ of $O_\Delta(N)$
literals, consider
\[
 D(w)=\sum_C T_C(w)+\sum_{\ell\in U}\ell(w).
\]
We give one law with gain $\Omega_\Delta(D(w)N^{-3/2})$ for every
solution with $D(w)\ge1$. Greedily color intersecting clauses differently
using at most $3\Delta-2$ colors and split each color into groups of at
most $\lfloor N/20\rfloor$ clauses. There are $O_\Delta(1)$ groups.

Give each group weight $n-1$. When chosen, use independent densities
$1-\varepsilon T_C(y)$ on its triples for a small positive rational
$\varepsilon$. Give each occurrence in $U$ weight $\varepsilon$ and, if
chosen, set that literal true. In both cases sample unused bits uniformly.
Since $\hat f_3=-\alpha/(n-1)$, the unnormalized gain from single triples
and literals is $\varepsilon\alpha D(w)$. For even $j$ the terms involving
$j$ triples vanish since $r_{3j-1}=0$. For odd $j\ge3$, Lemma~\ref{lem:rbounds}
bounds their absolute sum before weighting by
\[
 \alpha\binom{\lfloor N/20\rfloor}{j}\varepsilon^j
 (4\sqrt{j/n})^{3j-1}
 \le\alpha(C\varepsilon)^j(j/n)^{(j-1)/2}
 \le\alpha(C\varepsilon)^j j/n.
\]
After weighting and summing this costs $O_\Delta(\alpha\varepsilon^3)$.
Choose $\varepsilon$ small enough, divide by the total weight $\Theta_\Delta(N)$
and round probabilities as above.

Take $U$ to contain all literal occurrences. On a satisfied clause the
sum of the three signs plus their product is four if all are true and
zero otherwise. Thus $D(w)=4t_3(w)$. If $t_3(w)=0$ for some solution,
its complement is also a solution, so every answer succeeds against one
of them. For the second assertion take $U$ empty. By the critical clause
argument of Paturi, Pudl\'ak and Zane~\cite{PPZ}, flipping each variable
destroys a distinct clause with one true literal. Hence
$t_1(w)\ge N$ and $D(w)=m-2t_2(w)\ge2N-m$.
\end{proof}

The second argument also works locally. For a set $I$ of signed literals
let $\Gamma(I)$ be the clauses containing one of them. Under uniqueness
each true literal in $I$ has a distinct clause in $\Gamma(I)$ where it
alone is true. Take $U$ to contain the negations of $I$ and all literal
occurrences outside $\Gamma(I)$. If $a$ literals of $I$ are true,
the products in $\Gamma(I)$ sum to at least $2a-|\Gamma(I)|+2t_3^\Gamma$,
where $t_3^\Gamma$ counts all-true clauses there. The negations
contribute $|I|-2a$, so
$D(w)\ge |I|-|\Gamma(I)|+2t_3(w)$, by the same clause count.
A set maximizing $|I|-|\Gamma(I)|$ is found by bipartite matching on
literals and clauses, by taking the literals reachable from unmatched
literals by alternating paths of a maximum matching.

\subsection{A gain that grows with the distance from the midpoint}\label{ssec:local}

We now prove the algorithmic part of Theorem~\ref{thm:five}.
The identity $\hat f_2=-\alpha s/n$ suggests using information from
pairs of variables as soon as $s\ne0$. Five occurrences suffice to
force such information locally, unless we can change one or two bits
of a solution in many disjoint places.

Discard repeated clauses and write $m$ for the remaining count. Take
$\Delta=5$ and $\kappa=1/3$ in the first case of Theorem~\ref{thm:five}(ii).
In both cases $3m\le(6-3\kappa)N$, so at least $\kappa N/2$ variables occur
at most five times. Join variables sharing a clause and let $U_v$ be the
ball of radius two about $v$ in this graph of maximum degree $2\Delta$.
Call a sign pattern on $U_v$ \emph{stable} if it satisfies all clauses
contained there and changing any one or two distinct bits at distance
at most one from $v$ destroys this property. All clauses touching a
changed bit lie inside $U_v$.

\begin{lemma}\label{lem:local}
Suppose $\Delta\le5$ or the clause supports are distinct.
For each $v$ occurring at most five times we can compute a polynomial $L_v+Q_v$
on $U_v$, with homogeneous multilinear parts of degrees one and two,
that is at least one on every stable pattern. The rational coefficients
are bounded in terms of $\Delta$ alone.
\end{lemma}

\begin{proof}
We use the separation argument of Austrin and H{\aa}stad~\cite{AH}.
If no such polynomial exists, the vectors of single signs and pair
products of stable patterns have zero in their convex hull, by strict
separation. Thus some law on stable patterns has unbiased, pairwise
independent signs. Conversely, when separation is possible we can find
rational coefficients by linear programming. There are only finitely
many neighborhood types, so the size and cost of each system are bounded.

Under such a law every clause has an odd number of true literals almost
surely. Indeed, for literal signs $x,a,b$ on a satisfied clause,
\[
 2\,\mathbf{1}_{\{\text{exactly two true}\}}=x+a+b-xa-xb-ab
\]
by the clause identity of Li~\cite{LiBias}, and the right side has mean zero.
Thus $xab=1$ and the four allowed patterns are equiprobable. Two
different supports cannot share two variables, since the remaining
signs would agree up to a fixed sign.

Choose a literal $x$ of $v$ occurring at most twice. Whenever $x$ is
true it must be the sole true literal of some clause, by stability.
Each occurrence has probability $1/4$ of witnessing this, so there are
two. Write the first clause as $(x,a,b)$. If the supports differ,
write the second as $(x,c,d)$.
Then $\E xac=\E bc=0$, so $x,a,c$ are jointly uniform. All three can
be true, leaving neither clause with $x$ as its sole true literal.

Thus the two supports coincide, so $\Delta\le5$. Condition on $x$ true.
Flipping $v$ and the variable of $a$ preserves every clause on the
triple by parity. Outside it the flip of $v$ can only help, since both
occurrences of $x$ lie on the triple. By stability some outside clause
on the variable of $a$ must have its literal there as its only true one.
For each such clause, with another literal $c$, the signs $x,a,c$ are
jointly uniform since $\E xac=\E bc=0$. Its third sign is determined
by parity, so its conditional probability of being such a witness is
$1/4$. There are at most three such clauses, a contradiction.
\end{proof}

In Algorithm~\ref{alg:five} take $t=\lfloor\mu N\rfloor$ with rational $\mu>0$
sufficiently small and at most $1/20$. Intersecting neighborhoods have
centers at distance at most four, so the degree bound permits the greedy
choice. For a small positive rational constant $\varepsilon$ put
\[
 h_v(y)=1+\frac{\varepsilon}{1+z^2}
 \left(\frac{|s|}{n}L_v(y)-\operatorname{sgn}(s)Q_v(y)\right).
\]
The coefficients in Lemma~\ref{lem:local} are bounded, so $h_v$ is
nonnegative and has mean one under uniform signs.
\par\begin{algorithm}[H]
\caption{Sampling for sparse strict 3-CNF formulas}\label{alg:five}
\Input{A formula and radius $R$ as in Theorem~\ref{thm:five}(ii)}
\Output{One word in $\{\pm1\}^N$}
Discard repeated clauses and set $s\gets 2R-N+1$\;
\If{$s=0$}{
  \Return a word from the sampler of Proposition~\ref{prop:odd} with $U=\varnothing$\;
}
Greedily select $t$ disjoint $U_v$ with $v$ occurring at most five times\;
Compute $L_v,Q_v$ for each selected center by Lemma~\ref{lem:local}\;
\For{each selected $U_v$}{
  Sample the signs on $U_v$ with density $h_v$, independently across neighborhoods\;
}
Fill the remaining positions with independent uniform signs\;
\Return the resulting word\;
\end{algorithm}
Fix a solution $w$ and first suppose $s\ne0$. If at most a sufficiently small fixed fraction
of the selected patterns of $w$ are unstable, boundedness gives
$\sum_v(L_v+Q_v)(w)\ge t/2$. The terms meeting just one neighborhood
therefore give total gain at least
$\varepsilon\alpha |s|t/(2n(1+z^2))$.

For sets meeting $j\ge2$ neighborhoods use the estimate following
\eqref{eq:firstorder}, with a bounded number of terms per neighborhood.
Now $B_1\le Cx|s|/(j(1+z^2))$ and
$B_2\le C(1+z^2/j)/(1+z^2)$ are bounded. A factor $B_1$ cancels $1/x$
at cost $C|s|/(1+z^2)$. With pairs only,
$\eta_{2j-1}/x=\rho/x\le2|s|/(1+z^2)$.
Thus the error is $O(\varepsilon^2\alpha |s|/(1+z^2))$.
Lemma~\ref{lem:fourier} gives gain $\Omega(b_N\min\{1,z\})$.

For $s=0$ we allow repeated supports and use the same $\varepsilon$ in
Proposition~\ref{prop:odd}. If at most $\kappa N/4$ single flips preserve
satisfaction, then $t_1\ge(1-\kappa/4)N$ and
$D(w)=m-2t_2\ge2t_1-m\ge\kappa N/2$, giving gain $\Omega(N^{-1/2})$.

In either remaining case there are $\Omega(N)$ changes on one or two
bits preserving satisfaction that can be made independently. For $s\ne0$
take one change in each unstable neighborhood. For $s=0$ take an
independent set of flippable variables by the degree bound.
Under uniform guessing, distance to the nearest of the resulting
solutions has mean at most $N/2-\Omega(N)$, since optimizing over
each change saves $1/2$ in expectation. Changing one answer bit changes
this distance by at most one, so the bounded differences inequality
of McDiarmid~\cite{McDiarmid} bounds failure by $\exp(-\Omega(N))$.
Both samplers have density at most $\exp(C\varepsilon N)$ relative
to uniform guessing, with $C$ independent of $\varepsilon$.
Fixing $\mu$ and the instability fraction first, we can thus choose $\varepsilon$ small enough to preserve
exponentially small failure. No test for stability of the unknown
solution is needed. As before, rounding sampling probabilities to
$2N$ bits gives negligible error. This proves Theorem~\ref{thm:five}.

\subsection{The two exceptional windows}\label{ssec:window}

The coefficient $\hat f_3$ vanishes at $s=\pm\sqrt n$. At these radii we
can still use two clauses together. The sign of $\hat f_6$ makes the two
windows different. Here a single distribution must give the stated gain
against \emph{each} solution. The upper bound may therefore be proved by
averaging over any subset of solutions. We return to the probability of
hitting the union of their balls in Corollary~\ref{cor:some}.

\begin{theorem}\label{thm:window}
Suppose $b_N\ge N^{-\beta}$ as in Theorem~\ref{thm:sampler}, and let
$\delta=|1-z^2|$. For a sufficiently small absolute constant $\delta_0>0$ put
\[
 G_N=\begin{cases}
 b_N(1+z)^3/\sqrt N & \delta>\delta_0,\\
 N^{-2}+\min\{\delta^2,\delta/\sqrt N\} & \delta\le\delta_0,\ s>0,\\
 N^{-1}+\delta/\sqrt N & \delta\le\delta_0,\ s<0 .
 \end{cases}
\]
In cases \textup{(a)} and \textup{(b)} of Theorem~\ref{thm:sampler},
now allowing all $\delta$, a polynomial-time sampler gives gain at least
$cG_N$ against every solution. Conversely, for every large $N$ there is
a formula in $\Pten$ on which every distribution of answers has gain at
most $CG_N$ against some solution. This upper bound holds even for
formulas of maximum occurrence six and defect zero at every solution.
At $s=\sqrt n$ six is minimal under this defect condition. Without
it, four occurrences suffice for the upper bound throughout the stated range.
\end{theorem}

\begin{proof}[Lower bound]
It remains to consider $\delta\le\delta_0$. Here $\alpha\asymp N^{-1/2}$.
By the recurrence of Lemma~\ref{lem:fourier}, with $v=s/\sqrt n$,
\[
 n^{5/2} r_5=-v^5+10v^3-15v+O(1/n).
\]
Thus $|\hat f_6|\asymp N^{-3}$ with sign opposite to $s$, while
$|\hat f_3|\asymp\delta N^{-3/2}$, $|\hat f_2|\asymp N^{-1}$ and
$|\hat f_9|=O(N^{-9/2})$. Take $\delta_0$ rational and small enough for
these estimates. As before we have linearly many disjoint clauses,
using one clause per selected quartet in case \textup{(b)}.

For a clause with literal signs $u_i$ put $T=u_1u_2u_3$ and
$L=\sum_i u_i-\sum_{i<j}u_iu_j$. On a satisfied clause $L+T=1$.
For a multilinear polynomial $H$ in the literal signs of a block of
one or two disjoint clauses, use the density
\[
 1+\varepsilon\sum_{E:\,\hat H(E)\ne0}
 \frac{\hat H(E)}{\hat f_{|E|}}\prod_{i\in E}u_i
\]
on the answer bits, omitting zero numerators even when the denominator
also vanishes. Our polynomials have zero constant term and bounded
ratios, so this is a density for small fixed rational $\varepsilon>0$.
The contribution from one block is exactly $\varepsilon H$ evaluated
at the target. Choose $t=\Theta(N)$ disjoint blocks with $t\le N/20$,
independently sampled, and use uniform bits elsewhere.

For $s>0$ put $a=\min(1,\delta\lfloor\sqrt N\rfloor)$ and pair clauses
$A,B$. Use
\[
 H=|\hat f_6|(L_A+L_B+T_AT_B)
       +a|\hat f_3|(L_A+T_A+L_B+T_B).
\]
The first parenthesis equals $1+(1-T_A)(1-T_B)\ge1$ on solutions.
The one-block terms therefore give $\Omega(\varepsilon G_N)$.
For degrees $h=1,2,3,6$ the absolute ratios are respectively
$O(a/N+N^{-5/2})$, $O(a/\sqrt N+N^{-2})$, at most $a$, and one.
For $2\le j\le t$ each such ratio times $(N/j)x^h$, with $x$ as in
Lemma~\ref{lem:rbounds}, is at most $C(a\sqrt{j/N}+(j/N)^2)$.
Counting sets meeting $j$ blocks as in the proof of \eqref{eq:gain},
and using $\alpha/x=O(1)$, bounds the total error by
\[
 \sum_{j=2}^t(C\varepsilon)^j
 (a\sqrt{j/N}+(j/N)^2)^j
 =O\bigl(\varepsilon^2(a^2/N+N^{-4})\bigr)=O(\varepsilon^2 G_N).
\]
Here one can retain just two factors and bound the others by $2$.

For $s<0$ use single clauses with
$H=(|\hat f_3|+N^{-2})L+|\hat f_3|T$.
At $\hat f_3=0$ also include $\varepsilon T$ directly in the density.
Thus the cubic density coefficient always has magnitude $\varepsilon$
and the same sign on all blocks. Writing $S$ for the sum of the $t$
target products, the one-block gain is
$\varepsilon(t|\hat f_3|+(t-S)N^{-2})$.
The same error estimate with $a=1$ bounds the terms meeting at least
three blocks by $O(\varepsilon^3N^{-3/2})$. If $S\le t/2$, even the
whole error $O(\varepsilon^2/N)$ is harmless. Otherwise, the two-block
cubic products give $\varepsilon^2\hat f_6(S^2-t)/2=\Omega(\varepsilon^2 t^2 N^{-3})$.
The other two-block terms cost $O(\varepsilon^2 t^2 N^{-3}(\delta+N^{-1/2}))$,
since each contains a degree one or two ratio, gaining a factor
$O(\delta+N^{-1/2})$ in the estimate per pair of blocks.
Shrinking $\delta_0$ and then $\varepsilon$ proves the lower bound.
Rounding each law on at most $64$ outcomes using $2N$ bits
costs at most $64N\,2^{-2N}$ in all.
\end{proof}

\begin{proof}[Upper bound]
Fix an integer $J>2\beta+5$ and
choose $q\in\{J,J+1,J+2\}$ so that $m=(N-13q)/3$ is an integer.
For this construction encode the sign $+1$ by bit $0$ and $-1$ by bit
$1$, so a bit $b$ represents the sign $(-1)^b$.
Use $m$ disjoint parity quartets requiring even bit parity and $q$
disjoint blocks of thirteen variables described below. All clauses
forbid odd bit triples. Every solution has even bit parity on each
support, so it differs from the forbidden triple in one or three
positions and has defect zero. The formula belongs to $\Pten$ since $m=N/3-O(1)$.

Each block consists of two independent parts of sizes six and seven.
In each take bits $a,b,c,d$ and a bit $x_p$ for each $p$ in the first
two or all three positions of $(b,c,d)$, respectively. With $u,v$ the
other two bits of that list impose, by two clauses each,
\[
 x_p=0\ \Longrightarrow\ a=p,\qquad x_p=1\ \Longrightarrow\ u\ne v.
\]
If $a+b+c+d$ is odd, either choice forces $a=p$ for every selected $p$.
This is impossible in the seven-bit part. In the six-bit part it leaves
$a=b=c=h$, $d=1-h$. For $(p,h)=(b,0),(c,1)$, with $u$ the other bit
of $(b,c)$, add clauses forbidding $(x_p,a,p)=(1,h,h)$ and
$(x_p,u,d)=(0,h,1-h)$. These exclude both choices of $x_p$ in the
respective cases. Thus in each part the solutions are precisely
\[
 a+b+c+d=0,\qquad x_p=a+p\quad\text{over }\F.
\]
Every variable occurs at most six times. In terms of the three free bits
$a,b,c$, the coordinates of each part are distinct nonzero linear forms.
The seven forms sum to zero, while the six omit one and have nonzero sum.

Fix an answer $y$ and average over a uniform solution $w$. Within a block
call a subset of positions admissible if its forms sum to zero, so the
product of its signs is identically one. Every other product averages to
zero. The same holds on a quartet with just the empty and full sets
admissible. Thus in the Fourier expansion of $\E_w f(y\circ w)$ we sum
$\hat f_d\prod_{i\in E}y_i$ over unions $E$ of admissible sets, $d=|E|$.
Since the two parts use independent bits, each nonempty admissible
set in a block of thirteen has size at least three and at most twelve.
Let $M=m+O_J(1)$ count all admissible triples $A$ and put
$S=\sum_A\prod_{i\in A}y_i$. For $\delta\le\delta_0$ we claim that
\[
 \E_w f(y\circ w)-p_N
 =\hat f_3 S+\hat f_6\frac{S^2-M}{2}
   +\hat f_9\frac{S^3-(3M-2)S}{6}+O(N^{-2}).
\]
Expanding $S^2$ and $S^3$ shows that the two fractions sum the products
of the triple signs over pairs and triples of distinct admissible triples.
Omit choices using a block twice. This discards $O_J(1)$ pairs and
$O_J(N)$ triples at cost $O_J(N^{-3})$ in the displayed sums.

For $d\ge1$ the proof of Lemma~\ref{lem:fourier} gives, with $u=\sin x$
and $v=\cos x$,
\[
 |\hat f_d|=2^{-N}\big|[t^R](1-t)^{d-1}(1+t)^{N-d}\big|
 \le\frac1\pi\int_0^{\pi/2}u^{d-1}v^{N-d}\,dx
\]
by extracting the coefficient on the unit circle. The sum of $u^dv^{N-d}$
over all admissible selections is $T^m B^q$, where $T=v^3+u^3$ and
$B$ sums $u^dv^{13-d}$ over the admissible sets of one block of thirteen.
Here $T^2\le1-2u^2v^2$. On $[0,\pi/4]$ the remaining terms use a set of
size at least four in one block or meet at least four blocks, counting
each quartet as a block. Marking one such set or four nonempty blocks
bounds their sum by $C(u^4+N^4u^{12})T^{m-4}$. On $[\pi/4,\pi/2]$
use $B=O(v)$ and $q\ge3$. Dividing by $u$ and integrating gives at most
\[
 C\int_0^1 (t^3+N^4t^{11})e^{-cNt^2}\,dt=O(N^{-2}),
\]
using $t=u$ and $t=v$ on the two intervals. This proves the claim.

Since $|S|\le M\le N$, the cubic term is $O(N^{-7/2}S^2+N^{-5/2})$.
For $s<0$ direct substitution gives $O(N^{-1}+\delta/\sqrt N)$.
For $s>0$ the gain is at most
$C N^{-2}+C\delta |S|N^{-3/2}-cS^2N^{-3}$.
Completing the square gives $O(N^{-2}+\delta^2)$, and dropping the negative
term gives $O(N^{-2}+\delta/\sqrt N)$.

Finally let $\delta>\delta_0$. The same integral estimate, marking
$J$ nonempty blocks on the first interval and using $q\ge J$ on the
second, bounds all selections meeting at least $J$ blocks by
$O(N^J N^{-3J/2}+N^{-(J+1)/2})=o(G_N)$.
Selections meeting $1\le j<J$ blocks have degree $3j\le d\le12j$.
There are $O_J(N^j)$ such selections, and for fixed $d$ the recurrence
gives $|\hat f_d|\le C_J\alpha((1+z)/\sqrt N)^{d-1}$.
Their total is $O_J(\alpha(1+z)^2)$ since $(1+z)^3/\sqrt N=o(1)$.
This is $O(G_N)$. In every case averaging the bound over any law of $y$
gives the assertion for some solution. To obtain maximum occurrence
four, keep the $m$ quartets and just one clause per support in the
blocks of thirteen. Each variable there meets at most three supports.
All solutions used in the averaging argument remain solutions.

To see why six occurrences are necessary at $s=\sqrt n$, suppose that
every solution has defect zero and each variable occurs at most five times.
The solutions then form the affine space given by odd true count on each
clause. A fixed sign or pair product, found by elimination, gives
simultaneous gain $|\hat f_1|$ or $|\hat f_2|$, respectively, both $\Omega(N^{-1})$.
Condition a uniform answer on that sign or product agreeing with the
fixed value if the coefficient is positive and disagreeing if it is
negative. If no such sign or product is fixed, the uniform law on this
affine space is unbiased and pairwise independent. Since $n$ is a square,
$N=n+1$ is not divisible by three. Hence some $v$ lies on two
distinct supports. As in
Lemma~\ref{lem:local}, these share only $v$. Flipping $v$ alone, or
together with any neighbor, breaks parity on at least one support.
These are the only flips required in the proof of that lemma.
In particular, conditioning on the rarer literal of $v$ being true again
requires an outside witness with probability one, whereas at most three
outside clauses can supply one, each with probability $1/4$.
\end{proof}

\begin{corollary}\label{cor:some}
For $\delta\le\delta_0$, on every satisfiable strict formula of bounded
occurrence a polynomial-time sampler returns a word $Y$ satisfying
$\Pr[\min_{w\models\varphi}\dist(Y,w)\le R]\ge p_N+c(N^{-1}+\delta/\sqrt N)$.
With two or more solutions the same sampler gains at least $c/\sqrt N$.
\end{corollary}

\begin{proof}
If some three-variable clause support meets no other distinct support,
solve the clauses on it and guess the remaining bits uniformly. The fixed
bits agree with some global solution. Fixing one correct bit gains
$\alpha$ by Lemma~\ref{lem:fourier}, and the other two can only help.

Otherwise every variable belongs to a pair of overlapping, distinct
supports. A greedy packing gives $\Theta(N)$ variable-disjoint pairs,
since each selected pair meets only $O_\Delta(1)$ others. Take one clause
from each support. In the construction for $s>0$ use $\Theta(N)$ such
pairs, at most $N/20$, set $a=1$ and replace $|\hat f_6|$ in $H$ by $N^{-2}$.
Write the polynomial in variable signs, absorbing literal signs into its
coefficients. Now $T_AT_B$ has degree two or four, and
$|\hat f_4|\asymp N^{-2}$ by the recurrence, shrinking $\delta_0$ if
needed. The ratios in degrees one, two, three and four are respectively
$O(1/N),O(1/\sqrt N),O(1),O(1)$. Multiplying by $(N/j)x^h$ thus
costs $O(\sqrt{j/N})$ in each degree $h$, giving the same
$O(\varepsilon^2/N)$ error. The one-block terms give
$\Omega(\varepsilon(N^{-1}+\delta/\sqrt N))$ for either sign of $s$.

Finally mix this procedure equally with uniform guessing. Two distinct
centers give ball indicators whose Fourier coefficients at a coordinate
where they differ are $\alpha$ and $-\alpha$. Hence their symmetric
difference has uniform measure at least $2\alpha$, so their union has
measure at least $p_N+\alpha$.
\end{proof}

\section{Concluding Remarks}\label{sec:conclusion}

With five occurrences, the exponent threshold at the odd midpoint is
$1/2$. Can a larger constant in front of $1/\sqrt N$, or a factor of
$\log N$, force $\RP=\NP$ under uniqueness? Li~\cite{Li} assumes a guarantee
on all unique strict instances of odd length and obtains $\NP\subseteq\SZK$.

At four occurrences there is a distinction between balanced and
unbalanced signs. With two occurrences of each sign, Mizohata~\cite{MizB}
finds a solution in polynomial time under uniqueness. His counting
argument also limits the use of auxiliary bits. In a strict formula
of maximum occurrence four, suppose a law on isolated solutions makes
every bit unbiased. Each solution has at least $N$ clauses with one true
literal, hence at least $2N$ false literal occurrences. Their mean is
$3m/2\le2N$, so every variable has degree four and every clause has
odd true count almost surely. Its four odd patterns are then equiprobable
by unbiasedness. A sign occurring only once could never be true in an
all-true clause, since flipping that variable would preserve satisfaction.
A missing sign likewise contradicts isolation and unbiasedness. Thus the
formula must be balanced. The complexity at four occurrences without
balance remains open here.

For ten occurrences we do not know whether the odd-midpoint gain
$c/\sqrt N$ extends to all unique instances in $\Ften$. At
$s_N=\pm\sqrt{N-1}$ we obtain a gain of order $1/N$ on this class.
Can we reach $1/\sqrt N$ under uniqueness? The upper bound of
Theorem~\ref{thm:window} uses multiple solutions. Below the midpoint
it would also be useful to determine the threshold relative to $p_N$
when $p_N$ tends to zero. Mizohata's question~\cite{MizA} about a
gain of $1/N$ on all unique instances at half remains open here.

\end{document}